\documentclass[%
reprint,
superscriptaddress,
amsmath,amssymb,
aps,longbibliography,
floatfix,
]{revtex4-2}

\usepackage{graphicx}%
\usepackage{verbatim}
\usepackage[version=4]{mhchem}
\usepackage{xcolor}
\usepackage{physics}
\usepackage[normalem]{ulem}
\usepackage{pdfpages}
\usepackage{pgffor}
\usepackage[hidelinks]{hyperref}
\usepackage{cleveref}

\usepackage{siunitx}
\DeclareSIUnit\atom{atom}
\DeclareSIUnit\angstrom{\text{Å}}

\usepackage{booktabs}

\usepackage{bm}

\newcommand{\vp}{{\bm{p}}}
\newcommand{\vq}{{\bm{q}}}
\newcommand{\vs}{{\bm{s}}}

\newcommand{\vx}{{\bm{x}}}

\newcommand{\vtheta}{{\bm{\theta}}}

\newcommand{\editor}[2]{%
  \expandafter\newcommand\csname #1note\endcsname[1]{%
    \textcolor{#2}{(\textbf{#1:} \texttt{##1})}}%
  \expandafter\newcommand\csname #1\endcsname[1]{%
    \textcolor{#2}{##1}}%
  \expandafter\newcommand\csname #1cancel\endcsname[1]{%
    \textcolor{#2}{\sout{##1}}}%
  \expandafter\newcommand\csname #1change\endcsname[2]{%
    \textcolor{#2}{\sout{##1} ##2}}%
  \newenvironment{#1text}{\color{#2}}{\color{black}}
}

\definecolor{darkgreen}{HTML}{2E6F40}

\editor{SC}{black}
\editor{FB}{black}
\editor{JS}{black}
\editor{mc}{black}
\editor{AC}{black}

\makeatletter
\AtBeginDocument{\let\LS@rot\@undefined}
\makeatother

\begin{document}

\title{Simulating Long Timescale Processes with a Force-Free Integrator}

\author{Johannes Spies}
\affiliation{Laboratory of Computational Science and Modeling, Institut des Mat\'eriaux, \'Ecole Polytechnique F\'ed\'erale de Lausanne, 1015 Lausanne, Switzerland}

\author{Andrea Corradini}
\affiliation{Laboratory of Computational Science and Modeling, Institut des Mat\'eriaux, \'Ecole Polytechnique F\'ed\'erale de Lausanne, 1015 Lausanne, Switzerland}

\author{Sanggyu Chong}
\affiliation{Laboratory of Computational Science and Modeling, Institut des Mat\'eriaux, \'Ecole Polytechnique F\'ed\'erale de Lausanne, 1015 Lausanne, Switzerland}
\affiliation{(Present address): Luxembourg Institute of Science and Technology, 5, Avenue des Hauts-Fourneaux, L-4362 Esch-sur-Alzette, Luxembourg}

\author{Filippo Bigi}
\affiliation{Laboratory of Computational Science and Modeling, Institut des Mat\'eriaux, \'Ecole Polytechnique F\'ed\'erale de Lausanne, 1015 Lausanne, Switzerland}

\author{Michele Ceriotti}
\email{michele.ceriotti@epfl.ch}
\affiliation{Laboratory of Computational Science and Modeling, Institut des Mat\'eriaux, \'Ecole Polytechnique F\'ed\'erale de Lausanne, 1015 Lausanne, Switzerland}

\newcommand{\CSM}[1]{{\color{red}#1}}

\date{\today}%

\begin{abstract}

Interatomic potentials based on machine-learning (ML) techniques have \JS{greatly extended} the size and time scales accessible to molecular-dynamics simulations. 
A complementary approach to accelerate simulations uses an ML model to predict the evolution of an atomic-scale system with much longer strides than \JS{permissible} with conventional trajectory methods. 
The recently-proposed FlashMD~\cite{bigi+25nips} force-free integrator can reach one or two orders of magnitude longer time steps, and works transferably across chemical composition and thermodynamic conditions. 
We present a high-quality training dataset of trajectories computed with an \JS{$\mathrm r^2$SCAN-trained ML potential}, and a FlashMD model trained on it. We analyze the artifacts caused by the \JS{equipartition} violations that arise from the approximate nature of force-free integration, and show how they can be controlled and corrected to a large extent by using efficient generalized Langevin equation (GLE) thermostats.
We then demonstrate the use of FlashMD to study long-time-scale processes including different glassy systems and an archetypal biological model system. We find that in all cases FlashMD reproduces the key mechanisms at play, even though in some cases we observe deviations in dynamical rates\JS{. These deviations} are greatly reduced by \JS{the} application of GLE thermostatting schemes.

\end{abstract}

\maketitle

\section{Introduction}

Molecular dynamics (MD) simulations have become a core tool for understanding matter at the atomic scale~\cite{fren-smit02book,alle-tild17book}. Historically, their cost has been dominated by the evaluation of interatomic forces, which required expensive electronic structure calculations at every step. Machine-learned interatomic potentials (MLIPs)~\cite{behl-parr07prl,pozd-ceri23nips,bata+22nips,malosso2026highqualityhighinformationdatasetsuniversal-v1} have changed this picture, providing forces at close to ab-initio accuracy for a fraction of the cost. \JS{Given that} the cost is still high for large system sizes and long time scales, it is worthwhile to consider approaches that reduce the number of time steps required.

For all but the simplest systems, the trajectory is only approximately accessible through numerical integration. For long-time integration, the velocity Verlet (VV)~\cite{verl67pr} algorithm has emerged as the default choice for numerical integration of molecular systems. It approximately conserves a shadow Hamiltonian, keeping the energy error bounded over long simulation times if the time step is sufficiently small. In practice, the time step must resolve the fastest vibrations in the systems and is therefore limited to a few femtoseconds. A canonical example is liquid water, whose O--H stretch \JS{vibrations} require a time step of around \SI{0.5}{\femto\second} to correctly sample the dynamics of the system. Many chemically relevant processes unfold over nano- to \JS{milli}second timescales, which require $10^6$--$10^{12}$ integration steps. The computational cost of performing many energy and force evaluations often forces difficult trade-offs, such as adopting a less accurate or transferable model in exchange for faster evaluation.

Several strategies have been developed to overcome this constraint. One common approach is to increase the effective time step. Multiple time stepping integrates fast and slow modes with different step sizes~\cite{tuck+92jcp}, and constrained algorithms remove the fastest degrees of freedom altogether~\cite{ryckaert1977numerical}. Still, both methods retain a conventional integrator and therefore offer only moderate gains.

A more radical approach is to bypass numerical integration and instead learn the time evolution directly. Early work showed that graph neural networks can map phase-space states over strides beyond stable integration steps (MDNet~\cite{zheng2021learning}), and that molecular trajectories can be learned as a function of time (GICnet~\cite{ge2023fourdimensionalspacetime}, MDtrajNet-1~\cite{ge2026artificial}). TrajCast~\cite{thiemann2026forcefree} reaches forecast intervals of up to $30\times$ the MD timestep, and FlashMD~\cite{bigi+25nips} predicts positions and momenta after strides up to two orders of magnitude larger than the stable Verlet time step, skipping all intermediate force evaluations. A related line of work learns stochastic transition kernels instead of deterministic maps, using normalizing flows~\cite{klein2023timewarp} or diffusion models~\cite{schreiner2023implicit,jing2024generative}, for fixed thermodynamic ensembles and mostly for biomolecular or coarse-grained sampling. Other approaches focus on the data generation aspect~\cite{ripken2026learning}. None of these models are symplectic by construction and therefore give up the guarantees that make velocity Verlet reliable. A symplectic variant~\cite{bigi2026learning} restores this structure at the cost of requiring a fixed-point iteration to obtain trajectory samples on desired the symplectic manifold. SympNets~\cite{jin2020sympnets} enforce symplecticity through design choices, at the cost of constraining the set of admissible solutions.

\JS{Here, we take an application-centric view and focus on assessing inference capabilities of models that directly predict dynamics.} We generate a large dataset of MD trajectories using PET-MAD-S trained on MAD-1.5~\cite{malosso2026highqualityhighinformationdatasetsuniversal-v1}, which is based on the $\mathrm r^2$SCAN meta-GGA functional. From that, we train a universal FlashMD model covering strides from \SI{2}{\femto\second} to \SI{128}{\femto\second}. We demonstrate the applicability of our models on diverse tasks with different levels of difficulty\JS{,} while carefully analyzing physical failure modes and demonstrating effective remedies.

\section{Methods}

Our workflow consists of three stages. First, we run reference MD simulations with PET-MAD-1.5-S across a diverse set of systems (\cref{sec:trajectories}). Second, we filter the trajectories and extract pairs of phase-space coordinates separated by a stride $\tau$ (\cref{sec:dataset}). Third, we train FlashMD models for each stride on the pairs (\cref{sec:training}). We largely follow the architecture and training details devised in Ref.~\cite{bigi+25nips}, although we run longer trainings, use a larger dataset with increased chemical diversity, and have a higher quality of reference DFT.

\subsection{Problem setup}

Let us consider a system with $N$ atoms, specified by a phase-space coordinate $\vx=\begin{bmatrix}\vq&\vp\end{bmatrix}^\mathsf T\in\mathbb R^{6N}$ and a Hamiltonian function $H:\mathbb R^{6N}\to\mathbb R$. The dynamics of this system are governed by Hamilton's equations $\dot\vx=\Omega\nabla H(\vx),$ where $\Omega=\begin{bmatrix}0&I\\-I&0\end{bmatrix}$ is the symplectic matrix. Their solution defines the flow map $\Phi_\tau(\vx(t))=\vx(t+\tau).$ Velocity Verlet approximates this flow map $\Phi_\tau$ by composing small steps. Its conservation of symplectic structure improves long-term stability. FlashMD instead learns a model $f_\vtheta\approx\Phi_\tau$ that predicts the state after a single large stride $\tau.$  Using a Trotter split, we can recover different thermodynamical ensembles such as the canonical (NVT) and isothermal-isobaric (NPT) ensemble~\cite{tuckerman2023statistical}.

\subsection{Trajectories}
\label{sec:trajectories}

High-throughput MD simulations are performed \JS{using the PET-MAD-1.5-S model} for all entries of the MAD-1.5 dataset~\cite{malosso2026highqualityhighinformationdatasetsuniversal-v1,mazi+25ncomm} to generate the trajectories needed for FlashMD training. Compared to the previous FlashMD models, the training set benefits from two significant improvements. First, the training data of PET-MAD-1.5 has been obtained at a better DFT level of accuracy. Second, the MAD-1.5 dataset is larger and more diverse. The simulations for dataset generation adopt a two-step MD simulation approach: first, a \SI{10}{\pico\second} MD simulation under the NPT ensemble for bulk, compressible systems, and NVT for slab configurations or clusters to equilibrate the system under a wide range of conditions. Temperature, and pressure if NPT, are randomly drawn from the log-scale range between \JS{50 and \SI{5000}{\kelvin}} and \JS{\num{1e0} to \SI{e6}{\bar}}. \AC{Subsequently, a} 10 ps NVE simulation from which the energy-conserving reference trajectory is run, from which data can be sampled. A small time step of 0.25 fs is chosen so that symplecticity is best guaranteed and \JS{the highest-frequency} vibrations (e.g., water) are robustly described by  the reference data. For the NVT and NPT simulations, \JS{we use a GLE thermostat~\cite{ceri+10jctc,ceri+09prl}. For NPT, we use an isotropic barostat with a time constant of \SI{250}{\femto\second} driven by a GLE thermostat.} All simulations are performed with i-PI 3.1.1~\cite{ipicode} and the native implementations of the thermostats and barostats within.

\subsection{From trajectories to a dataset}
\label{sec:dataset}

In order to extract meaningful information from the large collection of datasets, and to ensure that the trajectories for training data generation are of sufficient quality, we employ a fixed set of filters. If any of the filters' conditions is violated, we discard the trajectory in its entirety. In particular, we want to make sure that the respective NVT simulation is free of uncontrollably rising temperatures and guard the unit cell from exploding in the NPT case. For NPT, we assess the volume at three stages of the simulation. Our filter ensures that the volume between the middle of the simulation and the final configuration has not changed by more than 100\%.
In the subsequent NVE simulations, we check that the mean NVE temperature remains within $\frac12\times$ and $2\times T_\text{target}$. Furthermore, we guard against energy drift in the NVE simulation by checking that $\left\vert H_\text{end}-H_0\right\vert/N\le\SI{1}{\milli\electronvolt\per\atom}.$ For this training set generation, we discard all trajectories that were conducted at a temperature higher than \SI{1000}{\kelvin} to balance training set size and thermodynamic diversity. In the NVE runs that contribute samples for the dataset, we explore a wide range of chemical compositions, densities and energies. Therefore, we think that it is \JS{often possible} to use our models for near-equilibrium MD simulations at temperatures higher than this boundary, as the typical energies and densities of these simulations will still be reasonably close to training data.

From the filtered trajectories, we create a dataset containing pairs of phase-space coordinates $(\vx(t), \vx(t+\tau))$ where $t$ refers to a point in time in the trajectory, and $\tau$ refers to a time step that we want to train a model on. We generate datasets from $\tau=\SI{0.5}{\femto\second}$ to \SI{128}{\femto\second}. Each trajectory dataset serves as a basin to extract samples from. From the \SI{10}{\pico\second} NVE simulations, we extract samples at evenly spaced time steps. We choose a spacing of \SI{250}{\femto\second}. \JS{Below that threshold, we assume time steps to be too correlated to contribute statistically significant information.} Using this procedure, we obtain 80 trajectory sample pairs from each NVE trajectory, \JS{each consisting of a normal frame and a time-reversed copy}.

In \cref{tab:dataset}, we show the number of structures that are excluded by each filtering stage. In total, we are left with around 10 million structures that we shuffle and divide into train, validation, and test splits to assess the quality of our models. Note that this procedure can potentially mix results from similar trajectories across splits. Due to the chaotic nature of many-body dynamics, the decorrelation time provides sufficient structural diversity.

\subsection{Model training}
\label{sec:training}

From the dataset, we train universal FlashMD models $f_\vtheta:\mathbb R^{6N}\to\mathbb R^{6N}$ for time steps from 2 to \SI{128}{\femto\second} using the \texttt{metatrain} framework~\cite{bigi+26jcp}. Each model $f_\vtheta$ maps the current phase-space point $\vx=\begin{bmatrix}\vq&\vp\end{bmatrix}^\mathsf T,$ together with the atom species, to the point $\vx^\prime=\begin{bmatrix}\vq^\prime&\vp^\prime\end{bmatrix}^\mathsf T.$ As in Ref.~\cite{bigi+25nips}, the backbone is a PET graph neural network~\cite{pozd-ceri23nips}. Instead of an energy, its per-atom readouts give the \JS{changes in positions $\Delta \vq=\vq^\prime-\vq$ and momenta $\Delta \vp=\vp^\prime-\vp$ directly}. We use a cutoff of \SI{8}{\angstrom} and three message-passing layers, with a total of \num{71.0} million parameters (the full list of hyperparameters used is reported in \cref{tab:hypers}). Every model covers all 102 elements of the dataset.

We minimize the mean absolute error (MAE) of the predicted positions and momenta, weighted equally: $\mathcal L(\vtheta,\vx,\vx^\prime)=\left\|f_\vtheta(\vx)-\vx^\prime\right\|_1.$ We average the loss over batches from the training dataset. For the positions and momenta, we apply fixed per-species scales. \JS{As opposed to what was done previously~\cite{bigi+25nips}, we adopted a data-driven approach in choosing per-species weights} and compute the scale factors on the training set as the root-mean-square displacement and momentum of each element. We found the mean absolute error to work best for our models as it is less susceptible to outliers in the dataset. PET~\cite{pozd-ceri23nips} is flexible and \JS{has proven effective in training universal MLIPs and FlashMD models}. Therefore, we follow Ref.~\cite{bigi+25nips} and choose it as a backbone architecture for our FlashMD models.

The \num{9.8} million samples (\cref{tab:dataset}) are split at random into training, validation, and test sets (90/5/5). We train for 300 epochs with the Adam optimizer at a learning rate of \num{5e-4}, a linear warm-up over the first \SI{1}{\percent} of steps followed by cosine decay, gradient clipping at 1.0 and a batch size of 256 structures. We keep the checkpoint with the lowest validation error.

\subsection{Assessing equipartition and dynamics}

Reference~\cite{bigi+25nips} warned about the possible violation of equipartition during FlashMD simulations and Ref.~\cite{bigi2026learning} linked the loss of equipartition to the non-symplectic nature of the flow map. This was tested in water by computing the per-species temperatures of H and O atoms during an NVT simulation. It was found that global thermostats lead to noticeable equipartition violations, with per-species temperatures differing by up to \SI{20}{\kelvin}, and that local thermostats such as those based on Langevin dynamics could attenuate this issue. Coupling with Langevin thermostats however alters the system's microscopic dynamics, so any dynamical property extracted from such simulations should be interpreted with care. In this work, we make the equipartition analysis more rigorous, extend it to arbitrary systems, and show how to estimate dynamical properties with FlashMD by removing the disturbance introduced by local thermostats.

Every MD simulation that correctly samples the classical canonical ensemble should, at equilibrium, satisfy equipartition of the kinetic energy for every vibrational degree of freedom~\cite{tuckerman2023statistical}. In other words, every momentum degree of freedom should have an average kinetic energy of $k_\mathrm BT/2$, where $k_\mathrm B$ is Boltzmann's constant and $T$ is the equilibrium temperature of the system. In crystalline solids, this can be directly verified by projecting the mass-weighted velocities onto the harmonic phonon eigenvectors of the ideal crystal and checking that every mode carries a kinetic energy of $k_\mathrm BT/2$. For diffusive systems, no such harmonic reference exists, but the vibrational density of states (VDOS) can be estimated from the Fourier transform of the velocity autocorrelation function (VACF) and compared against a reference simulation. The mass-weighted per-atom VACF is given by
\begin{equation}
    C(t) = \dfrac{1}{N}\sum_{i=1}^{N} m_i\,\big\langle \mathbf{v}_i(t')\cdot\mathbf{v}_i(t'-t)\big\rangle_{t'}
    \label{eq:vacf}
\end{equation}
where $m_i$ and $\mathbf{v}_i$ are the mass and velocity of atom $i$, $\cdot$ denotes the scalar product, and $N$ is the number of atoms. Since $C(t)$ is a real and even function, its Fourier transform reduces to a cosine transform:
\begin{equation}
    \widetilde{C}(\omega) = \dfrac{1}{\pi}\int_{0}^{+\infty}C(t)\cos(\omega t)\,dt,
    \label{eq:vdos}
\end{equation}
which is proportional to the average VDOS of the system. Because it is computed from the full MD trajectory, the VDOS includes anharmonic effects at all orders within the region of the potential energy surface sampled by the simulation. Each vibrational mode contributes to $\widetilde{C}(\omega)$ with an intensity proportional to its average kinetic energy, so that deviations from equipartition directly appear as distortions of the spectrum. Consequently, comparing $\widetilde{C}(\omega)$ with a reference NVE trajectory provides a strong, spectrum-resolved test of equipartition for any simulation that is meant to sample the classical canonical ensemble. 

The VDOS provides the characteristic vibrational signature of a system at given thermodynamic conditions, and its shape depends strongly on atomic masses, on the complexity of the microscopic structure and on the nature of local bonding environments. In crystals with one atom per primitive cell, only acoustic phonon branches are present, and the VDOS forms a single continuous band that vanishes at $\omega=0$~\cite{Ashcroft76}. In liquids, these features are typically smoothed out and the spectrum acquires a finite value at $\omega=0$, proportional to the self-diffusion coefficient~\cite{hansen2013theory} 
\begin{equation}
    D = \dfrac{1}{3}\int_0^{+\infty}C(t)\,dt = \dfrac{\pi}{3}\tilde{C}(0).
    \label{eq:diffcoeff}
\end{equation}
Molecular systems typically display more structured spectra. Intramolecular covalent bonds give rise to high-frequency stretching and bending modes that are spatially localized on a few atoms and only partially coupled to intermolecular motion~\cite{Praprotnik2004}. Consequently, intramolecular modes generally appear as well-defined peaks in the VDOS, while intermolecular modes produce broad, overlapping bands at lower frequencies. The broad range of frequencies in the VDOS of molecular systems, together with the weak coupling between different spectral regions, makes them a particularly stringent test of whether FlashMD preserves equipartition. Because energy exchange between modes is slow, even small violations of equipartition that are not corrected over time can lead to significant deviations from the reference VDOS. This makes it worthwhile to analyze more carefully the VDOS from FlashMD simulations and the effect of thermostats.

\subsection{Metadynamics with FlashMD}

In well-tempered metadynamics~\cite{laio-parr02pnas,bard+08prl}, a bias built from Gaussians is applied to a set of collective variables $\vs(\vq).$ The main parameters are the frequency $\tau_\mathrm d$ of applying the Gaussians $W_k=W_0\exp\left[-V(\vs_k,t_k)/{k_\mathrm{B}T(\gamma-1)}\right]$ with the corresponding peak height parameter $W_0$ and bias factor $\gamma.$ The free energy can be extracted from the converged bias $F(\vs)=-\frac{\gamma}{\gamma-1}V(\vs,t).$ Ideal FlashMD produces the dynamics of an unbiased Hamiltonian system $H_0=K+U$ over a time step $\tau.$ The metadynamics bias and thermostat can be combined with a FlashMD step through a symmetric Trotter splitting of the Liouvillian $\mathcal L=\mathcal L_\mathrm O+\mathcal L_V+\mathcal L_{H_0},$ leading to a propagator $$e^{\tau\mathcal L}\approx e^{\frac\tau2\mathcal L_\mathrm O}e^{\frac\tau2\mathcal L_\mathrm V}e^{\tau\mathcal L_{H_0}}e^{\frac\tau2\mathcal L_\mathrm V}e^{\frac\tau2\mathcal L_\mathrm O}$$ in which the flow of $H_0$ is replaced by the FlashMD map. $\mathcal L_\mathrm O$ is the Liouvillian of the Ornstein--Uhlenbeck step of the GLE thermostat~\cite{ceri+10jctc}. This is analogous to the use of multiple time stepping for slow biasing potentials~\cite{ferr+15jctc}, and in a similar way it requires an overall step that is short enough to integrate the bias force.

\section{Applications}

The paper that initially presented FlashMD already showed universal applicability, but neither covered the chemical diversity of the MAD-1.5 dataset nor expressed it on an $\mathrm{r}^2$SCAN-level of theory. In this paper, we train a universal model and show its capabilities on a wide range of tasks, comparing it to PET baseline runs, including also the type of long-timescale problems for which acceleration is most needed. Throughout the experiments, we observe that FlashMD reproduces static and dynamic properties with \JS{an} accuracy comparable with the reference MLIP when employing suitable corrections. We run all MD simulations using i-PI~\cite{ipicode} or LAMMPS~\cite{LAMMPS}.

\subsection{Dynamical properties of liquid water}
\label{sec:water}

\begin{figure*}[htbp]
    \centering
    \includegraphics[width=\linewidth]{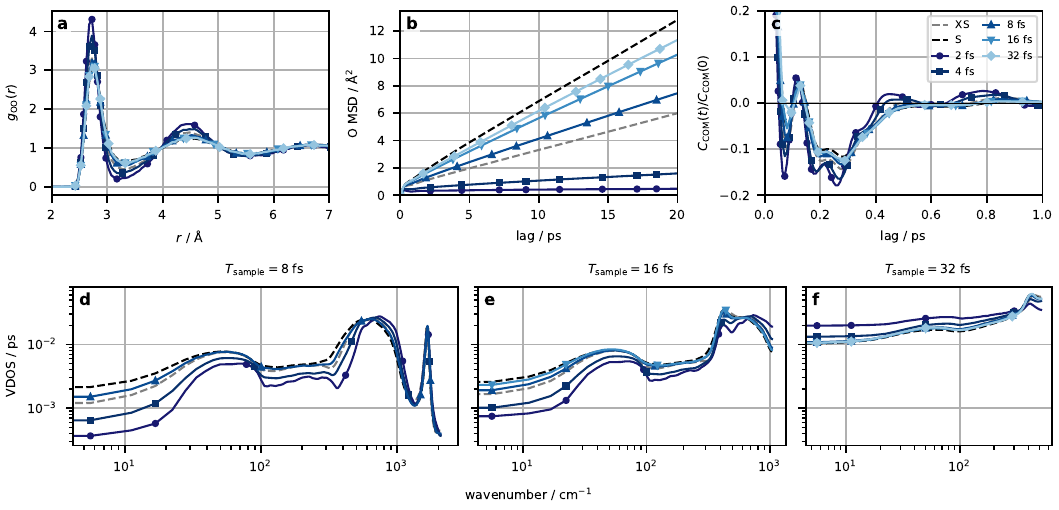}
    \caption{Dynamical properties of liquid water from NVE simulations with different models. \textbf{a} Radial distribution function of oxygen atom pairs. \textbf{b} Mean-square displacement to measure diffusion. \textbf{c} Velocity autocorrelation function. \textbf{d-f} Vibrational density of states. We group the results in three columns, one for each sampling rate $T_\text{sample}$. MLIPs and FlashMD runs were captured at a stride of \SI{8}{\femto\second}. Therefore, they share a plot with the \SI{8}{\femto\second} FlashMD model.}
    \label{fig:water}
\end{figure*}

Liquid water is a classical benchmark for molecular dynamics. Fast bond vibrations make it a challenging task, especially for predictors with large time steps. In this section, we show that, despite the problem complexity, dynamical properties can be \JS{accurately} reproduced by FlashMD. Our simulations are set up as follows. We simulate 128 water molecules in a periodic box of \SI{15.66}{\angstrom} length. After an equilibration at \SI{300}{\kelvin}, we run a \SI{500}{\pico\second} production NVE simulation starting from the final frame of the NVT equilibration. We run an array of simulations to obtain comparable results between MLIPs (PET-MAD-S and -XS) and our newly trained FlashMD models from \SI{2}{\femto\second} to \SI{32}{\femto\second}. All reference MLIP simulations of liquid water are run with a time step of \SI{0.5}{\femto\second}.

From the trajectories generated with said procedure, we measure a range of observables. We summarize our results in \cref{fig:water}. With the exception of two outlier\JS{s}, our FlashMD models show diffusion behavior similar to PET-MAD-S. FlashMD's results are more consistent with the baseline PET-MAD-S it was trained on than with \JS{the cheaper} PET-MAD-XS. Nevertheless, we also acknowledge that there is no clear trend visible as the \SI{16}{\femto\second} model is the one best recovering the PET-MAD-S diffusion coefficient \JS{and the \SI{2}{\femto\second} model the worst}. For the center-of-mass (COM) VACF, we see that all the models reproduce the qualitative behavior of the reference model. By predicting many steps ahead, our methods can only predict properties with a maximal resolution corresponding to the stride width. Therefore, we present the stride-dependent all-atom VDOS in three panels, each corresponding to a different stride.

\begin{table}[htbp]
    \centering
    \caption{Timing comparison of water simulations. For each model, we provide the total wall time the full $\SI{500}{\pico\second}$ NVE simulation took, the actual throughput, and the speed-up compared to the PET-MAD-S baseline.}
\begin{tabular*}{\columnwidth}{@{\extracolsep{\fill}} l
  S[table-format=1.2]
  S[table-format=2.2]
  S[table-format=2.2]
  @{}}
\toprule
model & {wall time (\si{\hour})} & {throughput (\si{\nano\second\per\day})} & {speedup} \\
\midrule
S & 5.55 & 2.16 & 1.00 \\
XS & 2.97 & 4.04 & 1.87 \\
\midrule
2 fs & 2.53 & 4.75 & 2.20 \\
4 fs & 1.28 & 9.34 & 4.32 \\
8 fs & 0.68 & 17.76 & 8.21 \\
16 fs & 0.33 & 36.06 & 16.67 \\
32 fs & 0.17 & 71.40 & 33.01 \\
\bottomrule
\end{tabular*}

    \label{tab:water-timings}
\end{table}

In \cref{tab:water-timings}, we provide precise timing information for the simulations of liquid water. As expected, FlashMD provides substantial speed-ups, measurable in actual wall clock performance, over the reference runs conducted at a gold-standard time step of \SI{0.5}{\femto\second} for this system. FlashMD can be up to $33\times$ faster than the MLIP run.

\subsection{Water VDOS purification}

\begin{figure}[htbp]
    \centering
    \includegraphics[width=\linewidth]{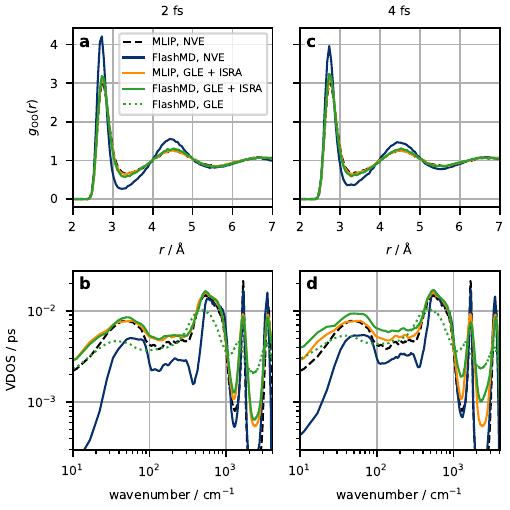}
    \caption{Detailed analysis of 2 and \SI{4}{\femto\second} time step runs, including ISRA purification. \textbf{a,c} Radial distribution functions. \textbf{b,d} Vibrational density of states.}
    \label{fig:water-isra}
\end{figure}

\Cref{fig:water} shows that FlashMD accurately recovers the dynamical properties of liquid water. Nevertheless, the 2 and \SI{4}{\femto\second} models are outliers: in particular, their VDOS noticeably deviates from the reference run. The concerning behavior of the NVE simulation is reinforced by the calculation of its average RDF: as depicted in \cref{fig:water-isra}~\textbf{a}~and~\textbf{c}, the 2 and \SI{4}{\femto\second} FlashMD models overestimate the strength of the maxima and the depth of the minima. These deviations from the reference suggest that these FlashMD models struggle to enforce equipartition in this simulation.

In order to recover from the failure, we repeat the \JS{2 and }\SI{4}{\femto\second} FlashMD simulations in the NVT ensemble applying a strong generalized Langevin equation (GLE) thermostat~\cite{ceri10phd,ceri+10jctc} to the run. In these experiments, we store trajectory snapshots at a rate of $T_\text{sample}=\SI{4}{\femto\second}$ and report the results in \cref{fig:water-isra}. Applying a GLE thermostat fixes the problems in the RDF. In panels~\textbf{a}~and~\textbf{c}, the dotted green curves now coincide with the NVE reference run from PET-MAD-S, indicating sampling of the correct equilibrium distribution.

Despite providing a very efficient way to sample the canonical ensemble, GLE thermostats noticeably perturb the dynamics of the system. This effect can be seen in the VDOS spectrum, indicated by the green dotted line in \cref{fig:water-isra}~\textbf{b}~and~\textbf{d}. Local thermostats typically lead to a broadening of vibrational peaks and to systematic shifts in the low-frequency limit, related to the self-diffusion coefficient by \cref{eq:diffcoeff}. Fortunately, Ref.~\cite{ross+18jcp} showed that it is possible to recover the unperturbed vibrational properties of a system without the need for microcanonical simulations: the vibrational disturbance introduced by the GLE thermostat can be predicted analytically, and the thermostatted spectrum can then be deconvolved to recover the unperturbed VDOS. This procedure is called Iterative Image Space Reconstruction Algorithm (ISRA) purification~\cite{ross+18jcp} and we give a brief introduction to it in \cref{sec:purifcation}. \Cref{fig:water-isra}~\textbf{b}~and~\textbf{d} show the impact of this correction on the \SI{4}{\femto\second} FlashMD simulation of liquid water using the GLE thermostat: the unperturbed GLE spectrum is shown by the dotted green line, and the corrected one by the solid green line. Compared to the \SI{4}{\femto\second} FlashMD NVE simulation (solid blue line), the corrected spectrum shows better agreement with the PET-MAD-S NVE reference run \JS{for} the low-frequency band, leading to a more accurate estimate of the diffusion coefficient of liquid water\JS{. T}he corrected spectrum also \JS{matches} the maxima and minima of high-frequency peaks \JS{and largely corrects the peak broadening}.

\subsection{Liquid sulfur VDOS purification}
\label{sec:sulfur}

\begin{figure*}[htbp]
    \centering
    \includegraphics[width=\linewidth]{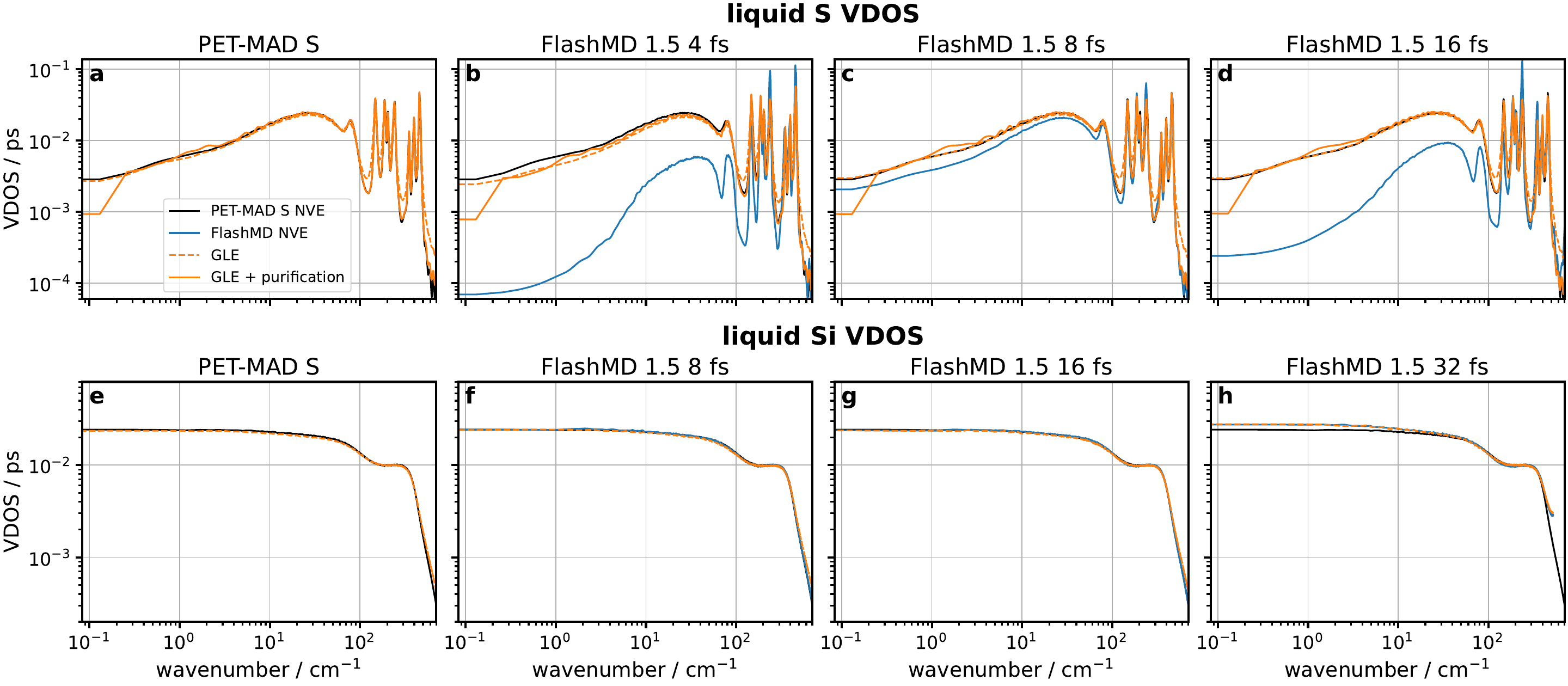}
    \caption{\textbf{a}-\textbf{d} Vibrational density of states of liquid sulfur in the molecular phase at $T\approx\SI{430}{\kelvin}$. From left to right: data for PET-MAD-S, FlashMD 1.5 4 fs, 8 fs, and 16 fs. The reference PET-MAD-S simulation performed in the NVE ensemble is shown by the black line in all plots. Blue lines represent FlashMD simulations in the NVE ensemble. Dashed orange lines represent results of simulations in the NVT ensemble with a GLE thermostat. Solid orange lines plot the ISRA-purified spectrum after 64 iterations. \textbf{e}-\textbf{h} Vibrational density of states of liquid silicon at $T\approx\SI{1700}{\kelvin}$. From left to right: data for PET-MAD-S, FlashMD 1.5 8 fs, 16 fs, and 32 fs. Due to the good agreement of all VDOS spectra, ISRA purification is not performed.}
    \label{fig:s_si_vdos}
\end{figure*}

We also repeat the analysis of the VDOS spectrum for the molecular phase of liquid sulfur, which consists predominantly of S$_8$ rings. We run two reference MD simulations using PET-MAD-S: one in the NVE ensemble with an average temperature of $T\approx\SI{430}{\kelvin}$ and one in the NVT ensemble with a target temperature of $T=\SI{430}{\kelvin}$ using a relatively weak smart sampling GLE thermostat with $t_\mathrm{opt}=64$ ps, $N_s=6$ and $\omega_{\max}/\omega_{\min}=10^3$, corresponding to a maximum optimized frequency of 521 cm$^{-1}$~\cite{ceri+09prl,ceri+10jctc}. We then run one NVE and one NVT simulation using the same initial condition and thermostat parameters with FlashMD at the time steps 4, 8, and 16 fs. All simulations are run for a total of 1 ns for a cubic 1000-atom box with a density of 1.766 g/cm$^3$, corresponding to the experimental density at 430 K~\cite{sulfur_density}. \Cref{fig:s_si_vdos} \textbf{a} shows the VDOS of liquid sulfur from the reference PET-MAD-S NVE (black line) and NVT simulations (dashed orange line). ISRA purification on the VDOS of the NVT simulation is shown as a solid orange line and recovers the NVE spectrum with high accuracy, including the shape and intensity of all peaks and the tail at the high-frequency end. The length of the time array used to compute the VACF determines the frequency resolution of the VDOS and of ISRA purification, which becomes slightly unstable in the $\omega\to0$ limit and distorts the first few bins of the VDOS.

\Cref{fig:s_si_vdos} \textbf{b}-\textbf{d} show the results of NVE (blue lines) and NVT (orange lines) simulations with the FlashMD 4, 8 and 16 fs models, respectively. The PET-MAD-S NVE reference trajectory is also reported as a black line. All NVE FlashMD simulations are characterized by noticeable errors in the VDOS, without a clear trend as a function of model stride. NVT simulations with the GLE thermostat successfully recover most of the vibrational spectrum, leading to results comparable with the PET-MAD-S NVT simulation. In particular, the $\omega\to0$ limit of the VDOS is in close agreement with the reference PET-MAD-S NVE simulation, highlighting that the choice of a smart-sampling GLE thermostat can successfully reproduce the unbiased value of the diffusion coefficient in 1 ns simulations. ISRA purification additionally improves peak widths and minima, leading to a final VDOS in close agreement with the reference NVE \JS{MD}.

\Cref{fig:so2cl2_vdos} shows the VDOS of liquid sulfuryl chloride, another molecular liquid with a complex VDOS spectrum. \JS{Also} in this case, NVE FlashMD struggles to reproduce the vibrational spectrum, but efficient smart-sampling GLE thermostats can substantially recover the reference VDOS, and ISRA purification further improves quantitative agreement between the VDOS curves in terms of the features (height and width) of vibrational peaks.

\subsection{Liquid--liquid phase transition in molten Si}
\label{sec:si-liquid-liquid}

\begin{figure}[htbp]
    \centering
    \includegraphics[width=\linewidth]{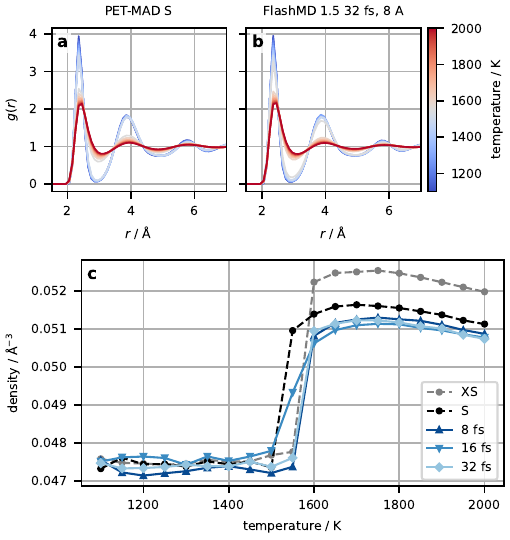}
    \caption{Properties of liquid silicon. \textbf{a,b} Radial distribution functions (RDF) of liquid silicon at different temperatures. The temperature is indicated by the color of the corresponding RDF. We compare the RDF from a baseline simulation with PET-MAD-S to a simulation with a larger time step from FlashMD. \textbf{c} Density as a function of temperature for different models. Markers refer to average values from NPT simulations, while lines are a guide to the eye.}
    \label{fig:si-liquid}
\end{figure}

Liquid water and sulfur provide challenging test cases for the simulation of dynamical behavior within a single liquid phase. A harder test \JS{still} is whether FlashMD remains accurate when the system undergoes a phase transition. We use liquid silicon as a test, as simulations predict a first-order liquid-liquid phase transition in the supercooled regime~\cite{sastry2003liquid,Vasisht2011,Remsing2018}. In order to probe the liquid-liquid phase transition, we run an array of NPT simulations at different temperatures from \SI{1100}{\kelvin} to \SI{2000}{\kelvin} at zero pressure. We thermostat the simulation with \JS{GLE}, with similar parameters as for liquid sulfur in \cref{sec:sulfur}. The simulation box contains 1000 silicon atoms. We run FlashMD simulations at 8, 16, and \SI{32}{\femto\second} time steps. The baseline simulations are conducted using a time step of \SI{1}{\femto\second}.

Both the baseline and FlashMD at \SI{32}{\femto\second} capture the liquid-liquid transition as a qualitative change in the RDF (\cref{fig:si-liquid}). FlashMD reproduces the same structural behavior as the baseline, even though the transition point is slightly shifted. Therefore, we also show the density as a function of temperature to precisely determine the transition temperature \JS{in panel \textbf{c}}. Here, it becomes evident that FlashMD is capable of producing a similar transition to PET-MAD-S because the transition temperature agrees with the baseline. We want to stress that the precise agreement is due to the use of a GLE thermostat. In \cref{sec:si-liquid-liquid-langevin}, we present results that show a \JS{large} shift in the transition observables when a \JS{weak} Langevin thermostat is used. A full set of RDFs can be found in \cref{fig:si-liquid-rdfs}. In \cref{fig:si-liquid-thermo}, we also provide further simulation details, such as enthalpy or diffusivity as a function of temperature. \Cref{fig:s_si_vdos} panels \textbf{e}-\textbf{h} show the VDOS of liquid silicon at $T\approx\SI{1700}{K}$. Liquid silicon is a simple (i.e., non-molecular) liquid, so its VDOS is smooth and almost featureless: it is approximately flat up to $\SI{50}{\per\centi\metre}$, followed by a shoulder that extends to $\SI{300}{\per\centi\metre}$. All \JS{GLE-thermostatted} FlashMD simulations accurately reproduce the reference VDOS, highlighting that equipartition is satisfied with good accuracy. The FlashMD \SI{32}{\femto\second} simulation (\cref{fig:s_si_vdos} \textbf{h}) slightly overestimates the low-frequency plateau due to aliasing of the high-frequency tail. \Cref{fig:ga_vdos} shows the VDOS of liquid gallium. Similarly to silicon, the VDOS is smooth and FlashMD reproduces it with good accuracy.

\subsection{Glassification of Si}

\begin{figure}[htbp]
    \centering
    \includegraphics[width=\linewidth]{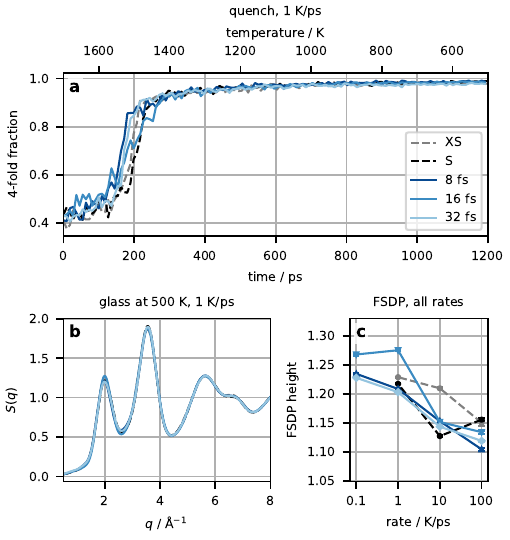}
    \caption{Properties of amorphous silicon. \textbf{a} Time evolution of the fraction of four-coordinated atoms during quenching. \textbf{b} Static structure factor for all models. \JS{\textbf{c} Quenching rate dependence of the maximum of the first sharp diffraction peak.} Lines are a guide to the eye.}
    \label{fig:si-glass}
\end{figure}

Simulations in \cref{sec:si-liquid-liquid} probe supercooled liquid silicon at fixed temperatures. A closely related but more challenging task is obtaining an amorphous structure by quenching from the melt. The quality of the resulting network strongly depends on the cooling rate. Realistic structures require rates of about \SI{0.1}{\kelvin\per\pico\second}, which is already costly with MLIPs~\cite{deringer2018realistic}. This is the regime where long-stride integration should pay off. For this reason, we perform melt-quench simulations at rates from 100 to \SI{0.1}{\kelvin\per\pico\second}. Our results for this series of experiments are shown in \cref{fig:si-glass}. 

First, we report the time evolution of the fraction of four-coordinated atoms during the quench \JS{in panel~\textbf{a}}. All simulations change from a low fraction of four-coordinated atoms, typical of the high-density liquid phase, to a four-coordinated network. As for water, FlashMD is capable of precisely recovering the structural transformation over time \JS{at all strides}. In \cref{fig:si-glass}, we show results for one quenching rate. The other quench rates exhibit the same behavior (\cref{fig:si-glasses}). \JS{We attribute this precise agreement of FlashMD with PET-MAD-S to the use of a GLE thermostat. In \cref{fig:si-glass-langevin} we show that a \JS{weak} Langevin thermostat fails to recover this agreement.}

Second, to assess the quality of the glass, we computed the static structure factor $S(q)$ for the glass after quenching and an equilibration period. We report \JS{it} in panel \textbf{b} of \cref{fig:si-glass}. We plot the structure factor of all runs and observe that they are in strong agreement with each other. \JS{The full static structure factors for all other quenching rates can be found in panel \textbf{f} of \cref{fig:si-glasses}. We also show the first sharp diffraction peak (FSDP) in panel \textbf{c} of \cref{fig:si-glass}, which follows the behavior of the reference PET-MAD-S simulations. Nevertheless, we acknowledge that the FSDP is a property \JS{that strongly depends on random fluctuations during the quench}. For a more rigorous analysis, one would need to average the results of multiple independent quenching runs. \JS{However, these results already confirm the structural similarity of} the glass obtained with FlashMD to the one obtained with the baseline MLIP.}

\JS{The glassification simulation with a quench rate of \SI{0.1}{\kelvin\per\pico\second} would have cost over 600 GPU hours with our setup and the PET-MAD \JS{S} MLIP. The same simulation performed with FlashMD at a \SI{32}{\femto\second} time step cost only 66.2 hours, approximately $10\times$ less.}

\subsection{Properties of solid GeTe}
\label{gete-glass}

Silicon is a single-element covalent network. Germanium telluride (GeTe) is a harder test. It is a phase-change material, which allows rapid and reversible switching between the amorphous and the crystalline phase. The large contrast in electrical resistivity between the two phases makes it a prototypical candidate for phase-change memory devices~\cite{Wuttig2007,Bruns2009}. Crystalline GeTe itself exists in two phases: a rhombohedral phase ($\alpha$-GeTe), stable up to $\sim\SI{700}{\kelvin}$, and a cubic phase ($\beta$-GeTe), stable at higher temperatures. The $\alpha$ phase can be viewed as a Peierls-distorted rocksalt structure, in which the Ge and Te sublattices are displaced relative to each other along the cubic [111] direction, accompanied by a small rhombohedral shear of the lattice~\cite{Chattopadhyay1987}. This distortion gives rise to three short and three long Ge-Te bonds, providing a structural indicator for the phase: the Ge-Te partial RDF of the $\alpha$ phase shows a split first-neighbor peak, whereas in the $\beta$ phase the six Ge-Te distances are equivalent and give a single, broader peak.

\begin{figure}[htbp]
    \centering
    \includegraphics[width=\linewidth]{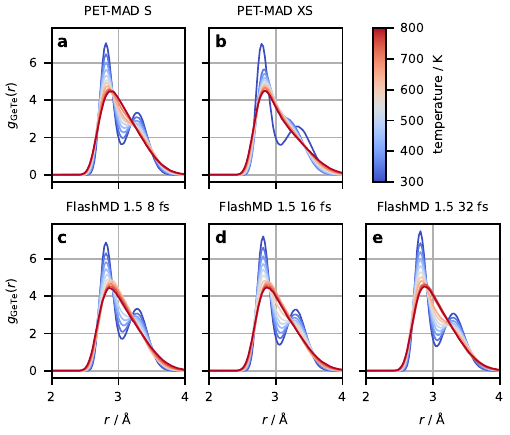}
    \caption{Ge-Te partial radial distribution function of \AC{crystalline} GeTe at different temperatures from simulations with different models. Each line corresponds to a simulation conducted at a temperature indicated by the color of the line. The first row contains MLIP baselines. We present results from our FlashMD models in the second row.}
    \label{fig:gete-crystal-rdf}
\end{figure}

First, we analyze the $\alpha$-$\beta$ transition of crystalline GeTe by running a temperature array of simulations in the NPT ensemble using a flexible barostat at zero pressure \JS{with a similar GLE thermostat configuration as in the simulations for liquid sulfur in \cref{sec:sulfur}}. The initial structure for all simulations is an $8\times8\times8$ supercell of the primitive rhombohedral unit cell of GeTe, containing 1024 atoms at a 50/50 ratio. We run MD simulations using a baseline MLIP model, and FlashMD at the time steps 8, 16, and \SI{32}{\femto\second}. At constant temperature and pressure, FlashMD and the baseline both recover the phase transition from the rhombohedral to the cubic phase. As mentioned above, this phenomenon can be clearly observed in the first peak of the Ge-Te partial RDF, as presented in \cref{fig:gete-crystal-rdf}. Here, one can \JS{see} that FlashMD exhibits the same behavior as PET-MAD-S: in the rhombohedral phase, \AC{the Ge and Te sublattices are displaced relative to each other} within the unit cell, leading to two peaks in the RDF. After the phase transition, the off-centering vanishes on average and the cell becomes cubic. We conclude that FlashMD is capable of generating accurate equilibrium properties of complicated materials and reproducing phase transitions that depend on small energy differences between competing structures.

\subsection{Glassification of GeTe}

\begin{figure}[htbp]
    \centering
    \includegraphics[width=\linewidth]{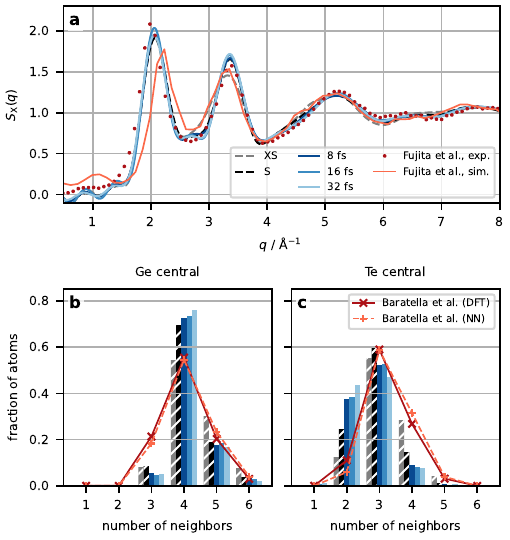}
    \caption{Properties of quenched GeTe for different models compared to baseline from \cite{baratella2024unveiling}. \textbf{a} Static structure factor. \textbf{b,c} Distribution of coordination numbers of amorphous GeTe, computed using cutoffs of \SI{3.0}{\angstrom} for Ge-Ge pairs, \SI{3.22}{\angstrom} for Ge-Te pairs and \SI{3.0}{\angstrom} for Te-Te pairs.}
    \label{fig:gete-glass}
\end{figure}

Following a similar protocol as in Ref.~\cite{gabardi2019priming}, we also investigate amorphous GeTe obtained from a melt-and-quench simulation. We use a GLE thermostat as for the previous simulations. We melt a cell of 1000 atoms at \SI{1300}{\kelvin}, equilibrate the liquid, and quench it to \SI{300}{\kelvin} at a rate of \SI{0.22}{\kelvin\per\pico\second}. \Cref{fig:gete-glass} compares the resulting amorphous structures. At all strides, FlashMD closely follows the PET-MAD-S baseline: the static structure factors in panel \textbf{a} overlap, and the distributions of coordination numbers agree. \JS{Our} $\mathrm r^2$SCAN-based structure factors track the experiments of Ref.~\cite{fujita2023pressureinduced} better than the PBE-based simulations. Compared with Ref.~\cite{baratella2024unveiling}, both PET-MAD-S and FlashMD yield a network with a larger fraction of four-coordinated Ge atoms \JS{as evident in panels \textbf{b} and \textbf{c}}. Because FlashMD inherits this feature from its baseline rather than introducing it, we attribute the difference to the underlying MLIP or DFT ground truths, not to the long-stride integration. In fact, the training set of Ref.~\cite{baratella2024unveiling} was computed with the PBE functional, while the training set of PET-MAD was computed with the $\mathrm r^2$SCAN functional~\cite{malosso2026highqualityhighinformationdatasetsuniversal-v1}. As for silicon, FlashMD preserves the structural description of the reference model for a disordered material, at 13$\times$ lower cost.

\subsection{Dynamical properties in alanine dipeptide}

In order to further demonstrate the universal applicability of our FlashMD models, we reproduce an example \JS{on a biophysical system} from Ref.~\cite{morr+11jcp} and run simulations with our models using the same colored-noise (GLE) thermostat designed to preserve long-time dynamics with a time constant of \SI{20}{\femto\second}. As a reference, PET-MAD-S with a \SI{0.5}{\femto\second} time step reaches \SI{10}{\nano\second} in around ten GPU-days, while FlashMD at a \SI{32}{\femto\second} time step covers \SI{10}{\nano\second} in around 17 hours. For each reference simulation, we ran five different walkers to obtain a total of \SI{50}{\nano\second} worth of trajectories.

\begin{figure}[tb]
    \centering
    \includegraphics[width=\linewidth]{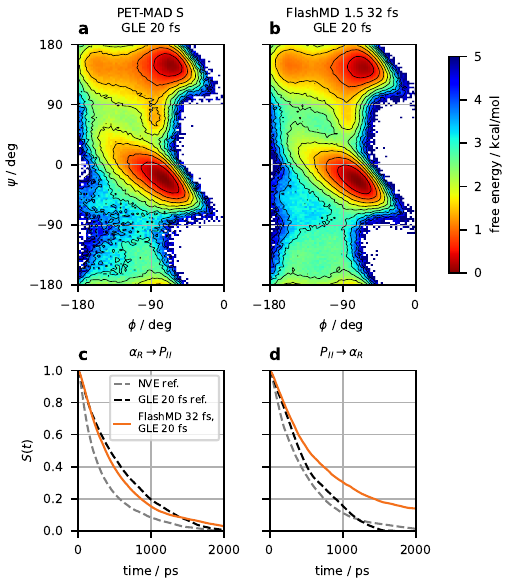}
    \caption{Comparison between PET-MAD-S and FlashMD 32 fs for alanine dipeptide. \textbf{a,b} Ramachandran plots of the free energy surface. \textbf{c,d} Survival times of selected metastable states.}
    \label{fig:ala2}
\end{figure}

The free energy surfaces in \cref{fig:ala2}\textbf{a,b} agree. Both show the $\alpha_R$ and $P_{II}$ basins with similar depths and barriers. For the dynamics, we computed survival probabilities of the two basins (\cref{fig:ala2}\textbf{c,d}), using an NVE PET-MAD-S run as a baseline. The $\alpha_R\to P_{II}$ decay of FlashMD matches both references. The $P_{II}\to\alpha_R$ decay of FlashMD is slower than the reference. The difference comes from rare, long residences in $P_{II}$ that a \SI{10}{\nano\second} trajectory with about a dozen transitions does not resolve. In \cref{fig:ala2-dihedrals}, we show the full evolution of the dihedral angles over time, showing the long residence times.

\subsection{Enhanced sampling for alanine dipeptide}

\begin{figure}[htbp]
    \centering
    \includegraphics[width=\linewidth]{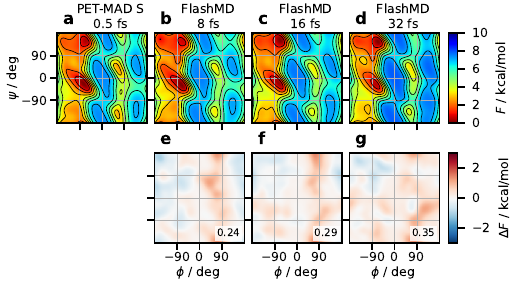}
    \caption{Metadynamics simulation for alanine dipeptide. \textbf{a-d} Free energy surface heat map depending on the CV. \textbf{e-g} Deviation of the column's FlashMD run from the baseline PET-MAD-S reference run. The number on the bottom right shows the root-mean-square deviation to the baseline run.}
    \label{fig:ala2-metad}
\end{figure}

Usually, slow dynamics involving high free energy barriers are studied with biased sampling. Here, we show that it is possible to combine FlashMD with traditional metadynamics to allow fast sampling of the free energy surface (FES) of a classical biophysical system. 

\JS{Well-tempered metadynamics simulations for alanine dipeptide are} set up as follows. We bias the backbone dihedrals $\vs=\begin{bmatrix}\phi&\psi\end{bmatrix}$ of alanine dipeptide solvated in water at \SI{300}{\kelvin} with Gaussians of width $\sigma=\SI{0.3}{rad}$ in both dihedrals, initial height $W_0=\SI{1.2}{\kilo\joule\per\mol},$ deposited every $\tau_\mathrm d=\SI{1024}{\femto\second},$ and bias factor $\gamma=8$ using PLUMED~\cite{PLUMED,trib+14cpc,bono+19nm}. The thermostat is the smart-sampling GLE thermostat, optimized for sampling motion on a time scale of $t_\mathrm{opt}=\SI{8}{\pico\second}$ and effective up to \SI{4170}{cm^{-1}}. We choose this configuration such that high-frequency peaks in the VDOS are still optimized with the thermostat. We run FlashMD at 8, 16, and \SI{32}{\femto\second} time steps, and PET-MAD-S at $\SI{0.5}{\femto\second}$ as a reference. For every model, we ran 8 independent simulations of \SI{1}{\nano\second} from the same configuration, each with its own bias, and estimate the free energy from the mean of their biases.

The resulting FES in \cref{fig:ala2-metad} shows that FlashMD samples a similar energy surface as the reference runs, at a much smaller total number of evaluations.

\JS{Despite the good agreement of the FES with the reference simulations, we notice an equipartition problem manifesting in the results of the FlashMD model with a stride of \SI{32}{\femto\second}. \AC{Even though the dynamics remain stable over the entire simulation duration, the biased atoms run significantly hotter than the surrounding solvent molecules. We attribute this issue to the fact that the biasing forces are integrated with the same large time step as the rest of the system. When this timestep becomes comparable to the typical timescale of the biased collective variables, resonance effects can appear, resulting in systematic overheating of a few vibrational modes. 
A similar localized heating is observed when applying the metadynamics bias in the outer step of a multiple time stepping simulation using conventional VV integration (an approach previously proposed in Ref.~\citenum{ferr+15jctc}}). All simulations with a shorter time step exhibit no violations of equipartition. This artifact is a consequence of the relatively fast dynamics of the dihedral angles, and not a consequence of the use of FlashMD to replace an MLIP in the integration of the atomic dynamics. We conclude that, provided that the collective variable chosen is suitably slowly varying, FlashMD is an excellent choice to accelerate metadynamics and similar biased sampling simulations.}

\section{Conclusions}

We show that \JS{FlashMD}, a long-stride force-free integrator, can be used in practice to simulate slow atomic-scale processes, from the relaxation of glasses and undercooled liquids to the conformational dynamics of alanine dipeptide.
The model we use closely follows previous versions of FlashMD, but is trained on a larger, more diverse set of trajectories computed from PET-MAD-1.5-S, a universal MLIP with r$^2$SCAN energetics. 
We investigate in depth the failure modes of this direct integrator, revealing how the breaking of some of the symmetries of Hamiltonian dynamics leads to an accumulation of errors that \JS{primarily manifests itself as} breaking of equipartition between different frequency ranges, distorting both the stationary distribution and the time-dependent observables.
We find that an efficient-sampling generalized Langevin equation thermostat reduces error accumulation, compensating the breaking of equipartition and restoring structural distributions that are very close to those of short-time-step, symplectic MD trajectories.
Time-dependent properties are distorted, but they can be largely recovered using a deconvolution scheme. 

Stable long-stride dynamics that are also accurate, generally applicable and symplectic, and that do not require complex self-consistent schemes that negate much of the computational advantage, have thus far proven elusive. 
Our results, spanning several challenging systems covering water, \JS{sulfur}, silicon, phase-change GeTe and alanine dipeptide, suggest that the pathologies introduced by the lack of symplectic behavior can be controlled and corrected to a large extent, making FlashMD a practical framework that can be used to investigate long-time processes with the accuracy of the r$^2$SCAN functional.

\section{Data Availability}

Trajectory generation, training, and experiment scripts will be made available on Zenodo at \href{https://doi.org/10.5281/zenodo.25004296}{\nolinkurl{10.5281/zenodo.25004296}} alongside the datasets used for training and evaluation. The models will be available at \href{https://huggingface.co/lab-cosmo/flashmd}{\nolinkurl{huggingface.co/lab-cosmo/flashmd}}.

\begin{acknowledgments}

We thank SCITAS at EPFL for providing early-access to the \texttt{lyra} cluster and the MIG partitions on \texttt{kuma}. Simulations and model training were done on infrastructure from the Swiss National Supercomputing Centre (CSCS), where we thankfully acknowledge resources from project \texttt{c35} and the SwissAI grant \texttt{aa002}. JS and FB were supported by the Swiss Platform for Advanced Scientific Computing. AC and MC acknowledge support by the NCCR Separations, a National Centre of Competence in Research funded by the Swiss National Science Foundation (grant number 229280).

\end{acknowledgments}

\onecolumngrid\clearpage

\setcounter{figure}{0}
\setcounter{table}{0}
\setcounter{equation}{0}
\setcounter{section}{0}

\renewcommand{\thefigure}{S\arabic{figure}}
\renewcommand{\thetable}{S\arabic{table}}
\renewcommand{\theequation}{S\arabic{equation}}
\renewcommand{\thesection}{S\arabic{section}}

\renewcommand{\theHfigure}{S\arabic{figure}}
\renewcommand{\theHtable}{S\arabic{table}}
\renewcommand{\theHequation}{S\arabic{equation}}
\renewcommand{\theHsection}{S\arabic{section}}

\section{Model and Training Details}

In \cref{tab:dataset}, we show an overview of the dataset and precise numbers for how many trajectories were discarded based on our predefined filters. Our final dataset has roughly 10 million trajectory pairs. \JS{We note that we trained a model with a cutoff of \SI{4.5}{\angstrom} for a first version for 300 epochs. For the final simulations, we later fine-tuned the same model to support a cutoff of \SI{8}{\angstrom} for 5 epochs.}

\begin{table}[h]
  \centering
  \caption{Dataset composition. Number of trajectories discarded by each filter, applied in the order listed (a trajectory is counted at the first filter it fails). Every remaining trajectory gives 80 samples (40 time origins spaced by \SI{250}{\femto\second}, each with its time-reversed copy).}
  \label{tab:dataset}

  \begin{tabular}{lrrr}
    \toprule
                                                              & NVT     & NPT     & total   \\
    \midrule
    simulated trajectories                                    & 53,056  & 163,747 & 216,803 \\
    \midrule
    $T_\text{target} > \SI{1000}{\kelvin}$                    & 18,416  & 57,020  & 75,436  \\
    cell volume blowup or not stabilized                      & ---     & 1,073   & 1,073   \\
    mean temperature outside $[T_\text{target}/2, 2T_\text{target}]$ & 8,424 & 8,800 & 17,224 \\
    energy drift $> \SI{1}{\milli\electronvolt\per\atom}$     & 3       & 104     & 107     \\
    incomplete or unreadable trajectory                       & 1       & 38      & 39      \\
    \midrule
    kept trajectories                                         & 26,212  & 96,712  & 122,924 \\
    samples                                                   & 2,096,960 & 7,736,960 & 9,833,920 \\
    \quad train / validation / test (90/5/5)                  & \multicolumn{3}{r}{8,850,528 / 491,696 / 491,696} \\
    \bottomrule
  \end{tabular}

\end{table}

In \cref{tab:hypers}, we present the hyperparameters used during model training. We indicate the batch size as an \textit{effective} batch size, as the batch was computed on multiple GPUs and then averaged. We used 32 GPUs, each handling a batch of 8 structures.

\begin{table}[h]
  \centering
  \caption{FlashMD architecture and training hyperparameters, identical for all time steps.}
  \label{tab:hypers}
  \begin{tabular}{ll}
    \toprule
    \multicolumn{2}{l}{\textbf{architecture}} \\
    cutoff (smoothing width)          & \JS{\SI{8}{\angstrom} (\SI{0.5}{\angstrom})} \\
    GNN layers                        & 3 \\
    attention layers per GNN layer    & 2 \\
    attention heads                   & 8 \\
    $d_\text{PET}$ / $d_\text{node}$ / $d_\text{feedforward}$ / $d_\text{head}$ & 256 / 1024 / 512 / 256 \\
    normalization, activation         & RMSNorm (pre-LN), SwiGLU \\
    momentum output                   & predicted as difference $\vp(t+\tau)-\vp(t)$ \\
    parameters                        & \num{71.0}\,M \\
    \midrule
    \multicolumn{2}{l}{\textbf{training}} \\
    loss                              & MAE on positions and momenta (weight 1 each) \\
    target scaling                    & fixed, per element (RMS of $\Delta\vq$ and of $\vp(t+\tau)$) \\
    optimizer                         & Adam, learning rate \num{5e-4} \\
    learning rate schedule            & linear warm-up (1\,\% of steps), cosine decay to 0 \\
    gradient clipping                 & 1.0 \\
    effective batch size              & 256 structures \\
    epochs                            & 300 \\
    model selection                   & best validation \texttt{rmse\_prod} \\
    precision                         & \texttt{float32} \\
    \bottomrule
  \end{tabular}
\end{table}

\section{Purification Methods}
\label{sec:purifcation}

We work in mass-scaled coordinates, $q = \sqrt{m}\,x$ and $p = p_x/\sqrt{m}$, where $x$ is the Cartesian coordinate, $p_x$ its conjugate momentum, and $m$ the mass of each degree of freedom. The thermostat acts independently on each degree of freedom through a canonical GLE~\cite{ceri+10jctc}, coupling $p$ to $N_s$ auxiliary momenta $\mathbf{s}$:
\begin{align}
  \dot{q} &= p, \nonumber \\
  \begin{pmatrix} \dot{p} \\ \dot{\mathbf{s}} \end{pmatrix}
  &= \begin{pmatrix} f(q) \\ \mathbf{0} \end{pmatrix}
  - \mathbf{A}_p \begin{pmatrix} p \\ \mathbf{s} \end{pmatrix}
  + \mathbf{B}_p \boldsymbol{\xi},
  \label{eq:gle} \\[6pt]
  \mathbf{A}_p &= \begin{pmatrix} a_{pp} & \mathbf{a}_p^T \\
                 \bar{\mathbf{a}}_p & \mathbf{A} \end{pmatrix}
  \in \mathbb{R}^{(N_s+1)\times (N_s+1)}, \nonumber
\end{align}
where $f(q) = F_x/\sqrt{m}$ is the mass-scaled force, $\boldsymbol{\xi}$ is a vector of $N_s+1$ independent Gaussian white noises, with $\langle \xi_i(t)\,\xi_j(t') \rangle = \delta_{ij}\,\delta(t-t')$, and $\mathbf{B}_p\mathbf{B}_p^T = k_BT(\mathbf{A}_p + \mathbf{A}_p^T)$. Because the same $\mathbf{A}_p$ acts on every mass-scaled coordinate, the GLE acts identically on each normal mode of the system.

For a harmonic mode of frequency $\omega_0$, $f(q) = -\omega_0^2 q$, and $\mathbf{x} = (q, p, \mathbf{s})^T$ follows an Ornstein--Uhlenbeck process $\dot{\mathbf{x}} = -\mathbf{A}_{qp}\mathbf{x} + \mathbf{B}_{qp}\boldsymbol{\xi}$, with
\begin{equation}
  \mathbf{A}_{qp}(\omega_0) =
  \begin{pmatrix} 0 & -1 & \mathbf{0}^T \\
                  \omega_0^2 & a_{pp} & \mathbf{a}_p^T \\
                  \mathbf{0} & \bar{\mathbf{a}}_p & \mathbf{A} \end{pmatrix},
  \qquad
  \mathbf{B}_{qp} = \begin{pmatrix} \mathbf{0}^T \\ \mathbf{B}_p \end{pmatrix}.
  \label{eq:aqp}
\end{equation}
For a canonical GLE, the Fourier transform of the velocity-velocity correlation function of the thermostatted oscillator, normalized to unit area on $[0,\infty)$, is
\begin{equation}
  \mathcal{K}(\omega, \omega_0) = \frac{2}{\pi}
  \left[\mathbf{A}_{qp}(\omega_0)
  \left(\mathbf{A}_{qp}^2(\omega_0) + \omega^2\mathbf{I}\right)^{-1}\right]_{pp},
  \label{eq:kernel}
\end{equation}
where $[\cdot]_{pp}$ denotes the diagonal element associated with $p$. $\mathcal{K}$ is a superposition of Lorentzian terms set by the eigenvalues of $\mathbf{A}_{qp}$, and it is independent of temperature and atomic masses. Treating an MD system as a set of independent oscillators with VDOS $\widetilde{C}(\omega)$, the thermostatted spectrum is approximately given by the convolution
\begin{equation}
  \widetilde{C}^{\mathrm{GLE}}(\omega) = \int_0^\infty \mathrm{d}\omega_0\,
  \mathcal{K}(\omega, \omega_0)\, \widetilde{C}(\omega_0).
  \label{eq:convolution}
\end{equation}
Discretizing Eq. \eqref{eq:convolution} on the frequency grid $\omega_i = i\,\Delta\omega$ gives
$\widetilde{\mathbf{c}}^{\mathrm{GLE}} = \mathbf{K}\widetilde{\mathbf{c}}$, where
$\widetilde{\mathbf{c}}$ and $\widetilde{\mathbf{c}}^{\mathrm{GLE}}$ collect the
values of $\widetilde{C}$ and $\widetilde{C}^{\mathrm{GLE}}$ on the grid and
$K_{ij} = \mathcal{K}(\omega_i, \omega_j)\,\Delta\omega$. Since direct inversion
is ill-conditioned and does not preserve positivity, we use the iterative image
space reconstruction algorithm (ISRA)~\cite{isra_citation_1,isra_citation_2} as
implemented in i-PI~\cite{litm+24jcp}:
\begin{equation}
  \mathbf{f}^{(n+1)} = \mathbf{f}^{(n)} \odot
  \frac{\mathbf{K}^T\widetilde{\mathbf{c}}^{\mathrm{GLE}}}{\mathbf{K}^T\mathbf{K}\,\mathbf{f}^{(n)}},
  \qquad \mathbf{f}^{(0)} = \widetilde{\mathbf{c}}^{\mathrm{GLE}},
  \label{eq:isra}
\end{equation}
with element-wise product and division. The multiplicative update keeps every iterate non-negative, and the iteration converges towards the non-negative least-squares solution of $\mathbf{K}\mathbf{f} = \widetilde{\mathbf{c}}^{\mathrm{GLE}}$. To avoid fitting statistical noise, we stop early, choosing the iteration from the L-curve of the residual $r_n = \lVert \mathbf{K}\mathbf{f}^{(n)} - \widetilde{\mathbf{c}}^{\mathrm{GLE}}\rVert^2$ against the roughness $l_n = \lVert \nabla^2 \mathbf{f}^{(n)} \rVert^2$. Because Eq.~\eqref{eq:convolution} is exact only for harmonic dynamics, the reconstruction is most reliable for intramolecular bands and least reliable at low frequency, where anharmonicity is strongest and statistical convergence
slowest.

\section{Applications}

\JS{Here, we provide additional information and plots to the analysis given in the main text. We group the applications by the studied material.}

\subsection{Water}

\begin{figure*}[htbp]
    \centering
    \includegraphics[width=\linewidth]{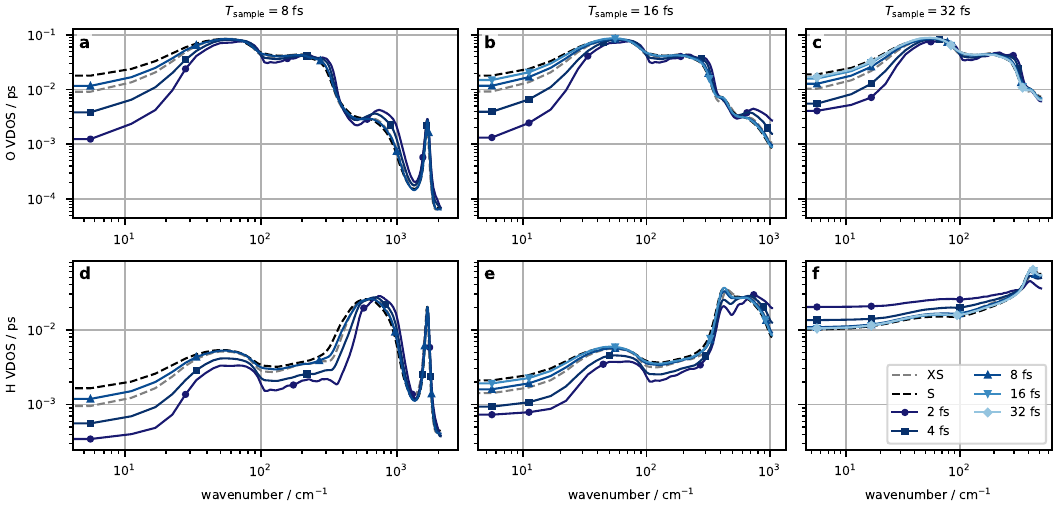}
    \caption{Vibrational density of states of liquid water computed with different models. We group the results in two rows, one for each element (top row: oxygen, bottom row: hydrogen). Each column corresponds to a sampling rate. MLIPs and FlashMD runs were captured at a stride of $\SI{8}{\femto\second}.$ Therefore, they share a plot with the $\SI{8}{\femto\second}$ FlashMD model.}
    \label{fig:water-vdos}
\end{figure*}

We simulate 128 water molecules at \SI{0.997}{\gram\per\centi\meter\cubed} with i-PI, \JS{for FlashMD models at all timesteps and reference MLIPs}. The NVE production runs start from the equilibrated end state of the NVT runs.

\JS{In \cref{sec:water}, we discuss dynamical properties of liquid water. There, we only show the full VDOS. For a deeper analysis, here we provide the VDOS grouped by atom type in \cref{fig:water-vdos}. Essentially, this provides a finer look at the computed observables than the second row of \cref{fig:water}. The results agree with the plots from the main text. Similar to \cref{sec:water}} all trajectories with frames at least as dense as $T_\mathrm{sample}$ are subsampled to it.

\subsection{Silicon}
\label{sec:si-liquid-liquid-langevin}

\begin{figure*}[htbp]
    \centering
    \includegraphics[width=\linewidth]{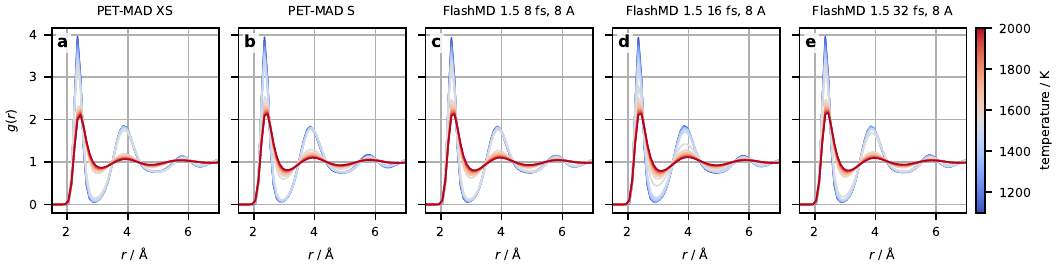}
    \caption{Radial distribution functions of liquid silicon for various models at different temperatures.}
    \label{fig:si-liquid-rdfs}
\end{figure*}

\begin{figure*}[htbp]
    \centering
    \includegraphics[width=0.5\linewidth]{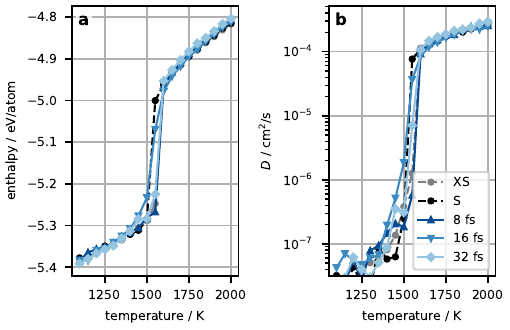}
    \caption{Results from liquid silicon temperature array. Actual measurements are indicated by markers. Lines are added for helping the eye. \textbf{a} Enthalpy versus temperature. \textbf{b} Diffusion coefficient versus temperature.}
    \label{fig:si-liquid-thermo}
\end{figure*}

\begin{figure*}[htbp]
    \centering
    \includegraphics[width=\linewidth]{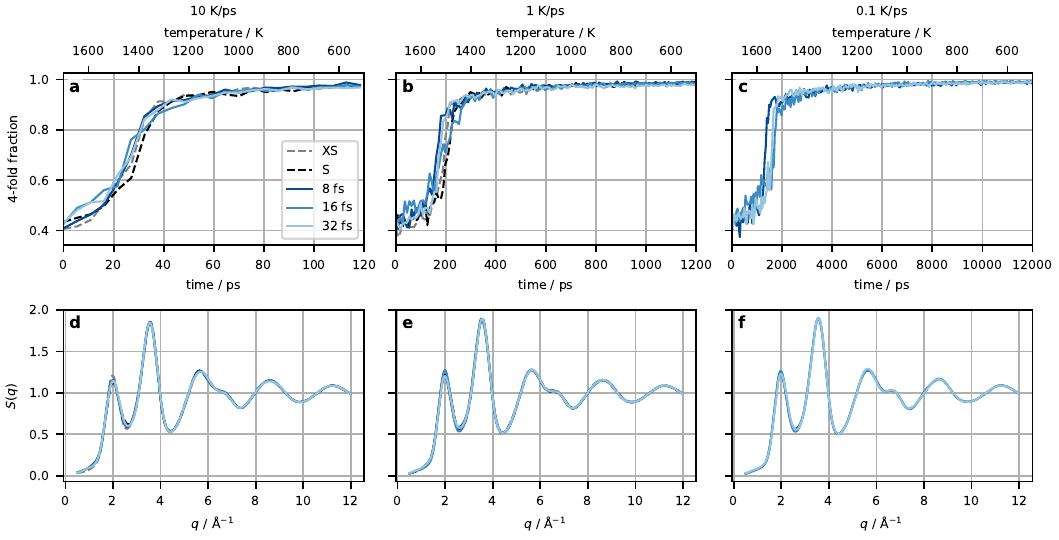}
    \caption{Detailed silicon quenching results at different rates for multiple models. \textbf{a-c} Fraction of atoms with coordination number four. \textbf{d-f} Static structure factor.}
    \label{fig:si-glasses}
\end{figure*}

\JS{All silicon runs presented in main use i-PI with 1000 atoms in the isothermal-isobaric ensemble at zero pressure, with a GLE thermostat (smart-sampling, $t_\text{opt}=\SI{64}{\pico\second},$ fitted up to \SI{521}{\per\centi\meter}) and an isotropic barostat ($\tau=\SI{500}{\femto\second}$) with its own GLE. PET-MAD-XS and S use a \SI{1}{\femto\second} time step. The liquid is simulated from \SIrange{1100}{2000}{\kelvin} in steps of \SI{50}{\kelvin}, starting from a PET-MAD-S liquid equilibrated at \SI{2000}{\kelvin}. Each simulation is run for \SI{500}{\pico\second}.}

\JS{In addition to the results of the main text, where we limit ourselves to the PET-MAD reference and one FlashMD simulation, here we show the RDFs for all models at all temperatures in \cref{fig:si-liquid-rdfs}. The RDFs are averaged over \SIrange{200}{300}{\pico\second} and enthalpies over the last \SI{100}{\pico\second}. As shown in the plots, we observe a good agreement between FlashMD and the baseline simulations. In \cref{fig:si-liquid-thermo}, we show enthalpies and diffusion coefficients estimated from the liquid silicon simulations. These are meant to support the results shown in \cref{fig:si-liquid}, where we only present the density. Nevertheless, we also want to show that FlashMD models are good at reproducing other quantities like enthalpies and diffusion coefficients in liquid silicon.}

\JS{For the quench, each model starts from the end of its own \SI{1700}{\kelvin} liquid run. The thermostat target temperature is ramped linearly from \SI{1700}{\kelvin} to \SI{500}{\kelvin} at 100, 10, 1, and \SI{0.1}{\kelvin\per\pico\second} (PET-MAD only down to \SI{1}{\kelvin\per\pico\second}), followed by a \SI{1500}{\pico\second} hold at \SI{500}{\kelvin}. In the first row of \cref{fig:si-glasses}, we extend the results from \cref{fig:si-glass} in the main text, where we only showed results for a single quench rate. The results here show a similarly good agreement between the MLIP runs and FlashMD. Coordination numbers are counted with a \SI{2.85}{\angstrom} cutoff. To characterize the glass, we compute the $S(q)$ from $g(r)$ over the last \SI{1000}{\pico\second} of the hold, as shown in the second row of \cref{fig:si-glasses}.}

\begin{figure*}[htbp]
    \centering
    \includegraphics[width=0.5\linewidth]{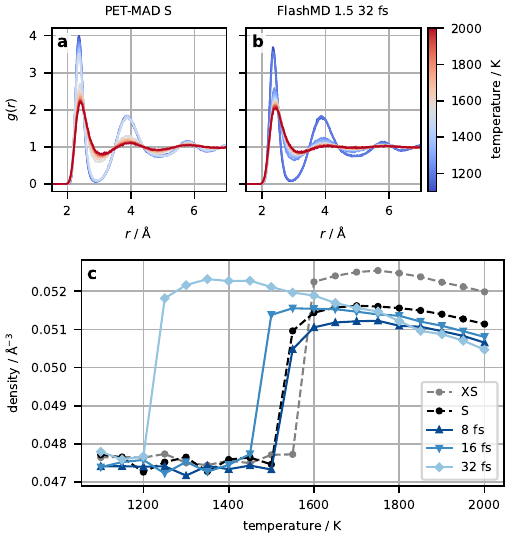}
    \caption{Properties of liquid silicon with a Langevin thermostat. \textbf{a,b} Radial distribution functions (RDF) of liquid silicon at different temperatures. The temperature is indicated by the color of the corresponding RDF. We compare the RDF from a baseline simulation with PET-MAD-S to a simulation with a larger time step from FlashMD. \textbf{c} Density as a function of temperature for different models. Markers refer to average values from NPT simulations, while lines are a guide to the eye.}
    \label{fig:si-liquid-langevin}
\end{figure*}

\begin{figure*}[htbp]
    \centering
    \includegraphics[width=0.5\linewidth]{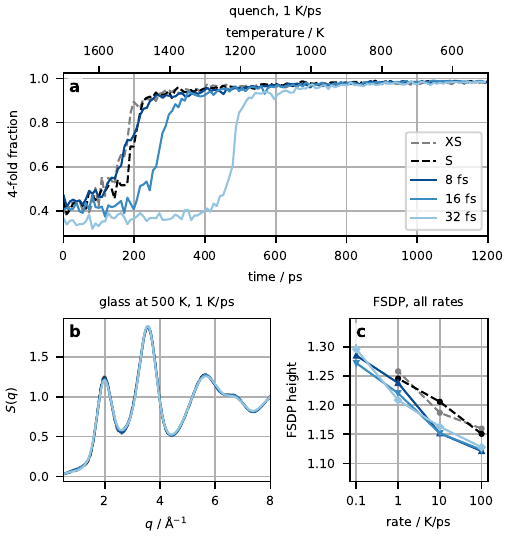}
    \caption{Properties of amorphous silicon with a Langevin thermostat. \textbf{a} Time evolution of the fraction of four-coordinated atoms during quenching. \textbf{b} Static structure factor for all models. The inset shows the quenching rate dependence of the maximum of the first sharp diffraction peak. Lines are a guide to the eye.}
    \label{fig:si-glass-langevin}
\end{figure*}

\JS{In \cref{sec:si-liquid-liquid} we present results obtained with a GLE thermostat. In \cref{fig:si-liquid-langevin} and \ref{fig:si-glass-langevin}, we present results from analogous simulations performed with a weak Langevin thermostat. The plots share the same setup as the results in \cref{fig:si-liquid} and \cref{fig:si-glass}. We observe a clear degradation in the capabilities of FlashMD to reproduce an accurate transition behavior when using a weak Langevin thermostat. The precise location of the phase transition cannot be identified from the temperature-dependent densities in \cref{fig:si-liquid-langevin}. In \cref{fig:si-glass-langevin}, the evolution of four-coordinated atoms is shifted to later in the quench.}

\subsection{GeTe}

\begin{figure*}[htbp]
    \centering
    \includegraphics[width=0.5\linewidth]{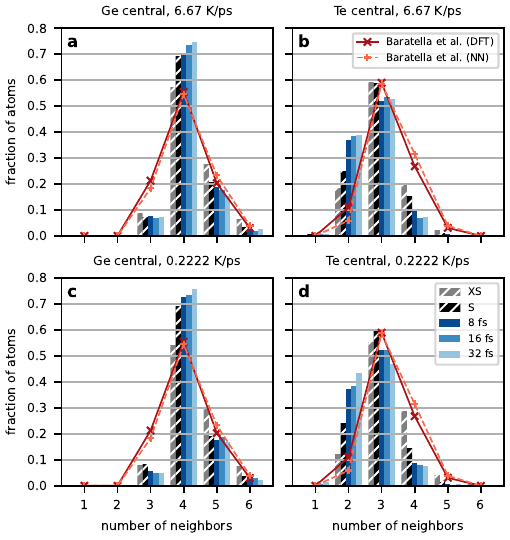}
    \caption{Coordination of amorphous GeTe split by atom for different quenching rates compared to baseline from \cite{baratella2024unveiling}.}
    \label{fig:gete-glass-coordination}
\end{figure*}

\begin{figure*}[htbp]
    \centering
    \includegraphics[width=\linewidth]{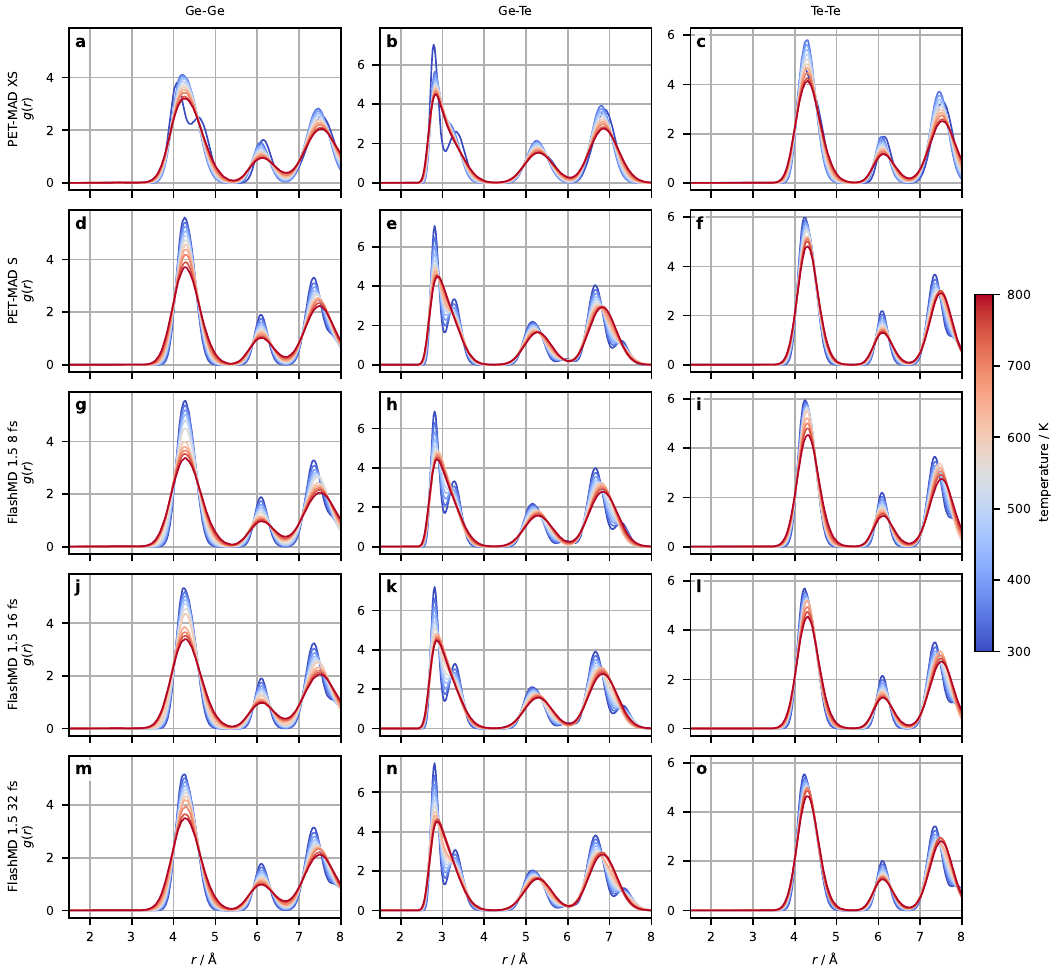}
    \caption{Detailed results for GeTe crystal RDFs for different models.}
    \label{fig:gete-crystal-rdfs}
\end{figure*}

\begin{figure*}[htbp]
    \centering
    \includegraphics[width=\linewidth]{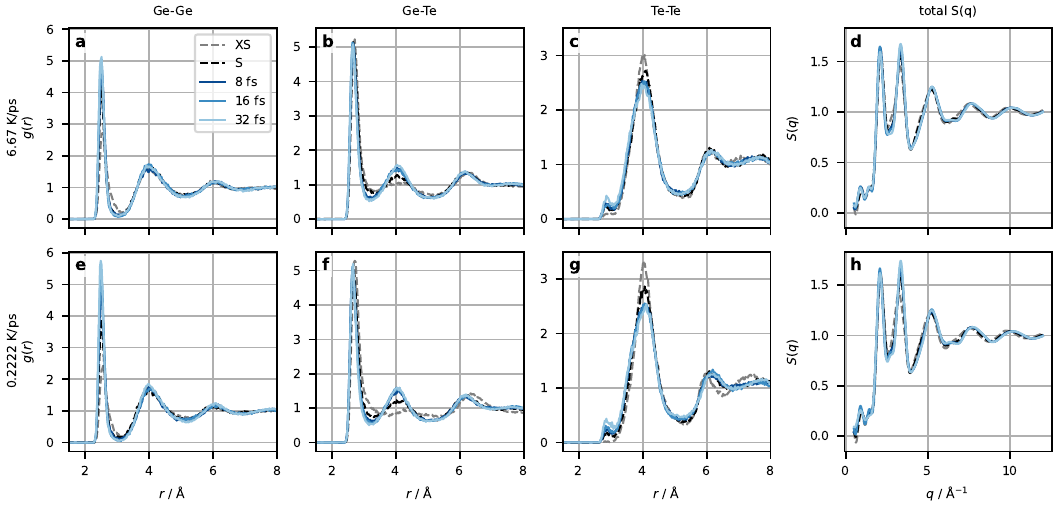}
    \caption{Detailed results for amorphous GeTe at different quenching rates for various models. Each row contains results for one quenching rate. The first three columns (panels \textbf{a-c} and \textbf{e-g}) contain partial RDFs. The last column (panels \textbf{d} and \textbf{h}) contains the total intermediate scattering function.}
    \label{fig:gete-glass-rdf}
\end{figure*}

For the experiment in \cref{gete-glass}, we use density values from \cite{weber2017experimental}. The crystal NPT runs are \SI{600}{\pico\second} long, and the RDFs are averaged after discarding the first \SI{200}{\pico\second}. The glass is quenched at fixed density with a linearly ramped \JS{GLE} thermostat from \SI{1300}{\kelvin} to \SI{300}{\kelvin}, taking \SI{150}{\pico\second} at \SI{6.67}{\kelvin\per\pico\second} and \SI{4500}{\pico\second} at \SI{0.2222}{\kelvin\per\pico\second}, followed by a \SI{1500}{\pico\second} hold at \SI{300}{\kelvin}.

\JS{In \cref{fig:gete-crystal-rdf}, we only show the part of the RDF that is relevant to identify the structural phase transition. For completeness, here we report the full} partial RDFs and the $S(q)$ that are computed from 50 frames of the last \SI{1000}{\pico\second} of the hold at \SI{300}{\kelvin} for both quenching rates. Crystal RDFs are shown in \cref{fig:gete-crystal-rdfs}, glass RDFs and $S(q)$ in \cref{fig:gete-glass-rdf}, and coordination in \cref{fig:gete-glass-coordination}. Unlike \cite{baratella2024unveiling}, we do not observe subsequent crystallization \JS{when reheating the system}. We hypothesize that this is due to the stable glass obtained for both the MLIPs and the FlashMD model, closely following the reference. Therefore, this error cannot be attributed to the quality of the FlashMD model and hints that there is an expressivity gap in the baseline model.

\subsection{Alanine Dipeptide}

\begin{figure*}[htbp]
    \centering
    \includegraphics[width=\linewidth]{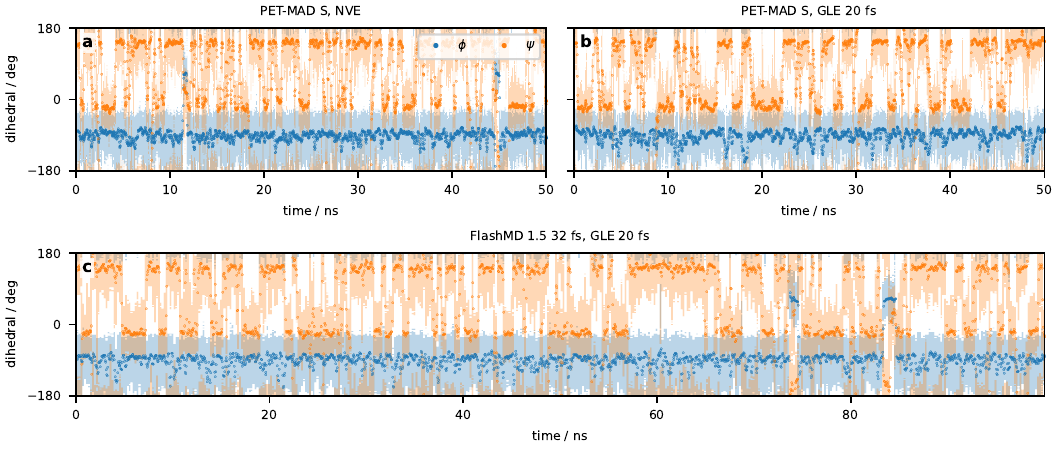}
    \caption{Time evolution of the backbone angles in alanine dipeptide. The first row contains (short) reference runs with an MLIP (panels \textbf{a} and \textbf{b}), while the second row contains a long run with the long-stride FlashMD 32 fs model (panel \textbf{c}).}
    \label{fig:ala2-dihedrals}
\end{figure*}

Simulations are run with i-PI. The PET-MAD-S runs (NVE and GLE, \SI{0.5}{\femto\second} time step) cover \SI{50}{\nano\second} each, the FlashMD \SI{32}{\femto\second} run with the same GLE covers \SI{100}{\nano\second}. The backbone dihedrals are $\phi = $ C--N--C$_\alpha$--C and $\psi = $ N--C$_\alpha$--C--N. \JS{We show the} time evolution \JS{of the backbone angles} in \cref{fig:ala2-dihedrals}. From these plots, one can assess the long residence times in the metastable states. \JS{To identify these states, we use the same range for $-110^\circ<\phi<-60^\circ$ and $\psi$ as Ref.~\cite{morr+11jcp}. According to their scheme, the $\alpha_R$ state is identified by $-40^\circ<\psi<10^\circ,$ and the $P_{II}$ region by $110^\circ<\psi<180^\circ.$}

\subsection{Additional considerations about equipartition}

\begin{figure*}[htbp]
    \centering
    \includegraphics[width=0.95\linewidth]{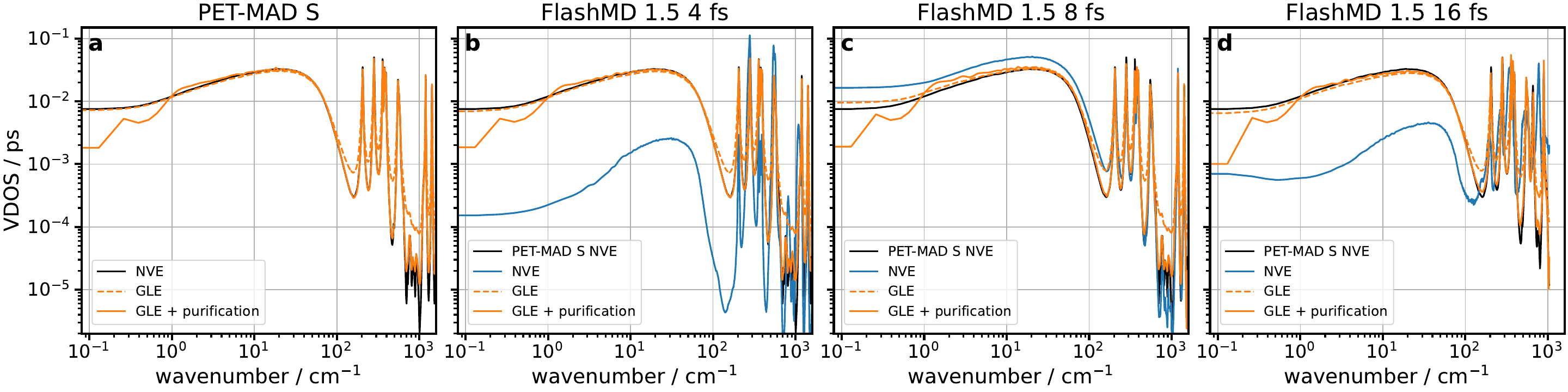}
    \caption{Vibrational density of states of liquid sulfuryl chloride. From left to right: data for PET-MAD-S, FlashMD 1.5 4 fs, 8 fs, and 16 fs. The reference PET-MAD-S simulation performed in the NVE ensemble is shown by the black line in all plots. Blue lines represent FlashMD simulations in the NVE ensemble. Dashed orange lines represent results of simulations in the NVT ensemble. Solid orange lines plot the ISRA-purified spectrum after 64 iterations.}
    \label{fig:so2cl2_vdos}
\end{figure*}

\begin{figure*}[htbp]
    \centering
    \includegraphics[width=0.95\linewidth]{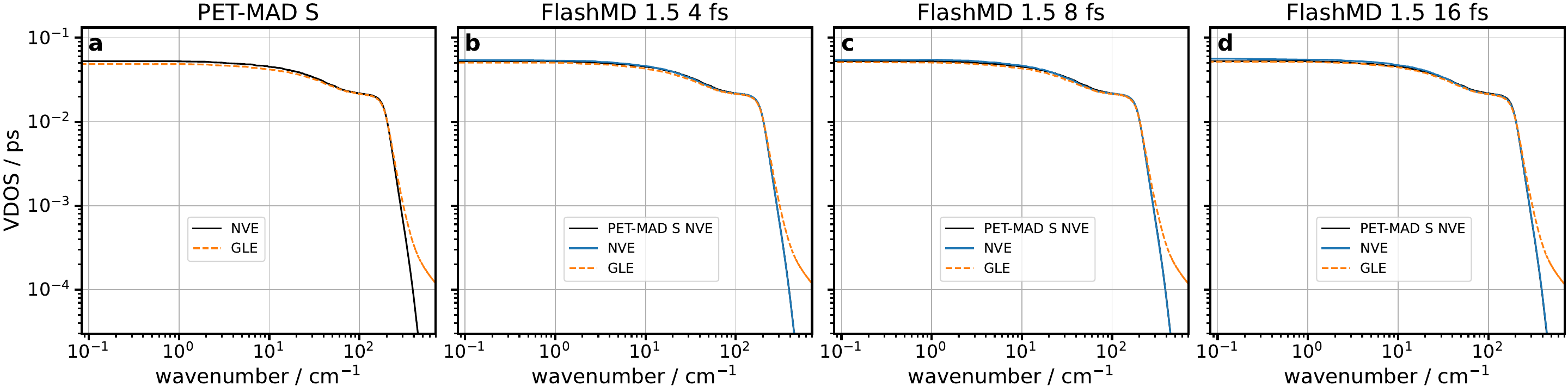}
    \caption{Vibrational density of states of liquid gallium. From left to right: data for PET-MAD-S, FlashMD 1.5 4 fs, 8 fs, and 16 fs. The reference PET-MAD-S simulation performed in the NVE ensemble is shown by the black line in all plots. Blue lines represent FlashMD simulations in the NVE ensemble. Dashed orange lines represent results of simulations in the NVT ensemble.}
    \label{fig:ga_vdos}
\end{figure*}

\Cref{fig:so2cl2_vdos} and \ref{fig:ga_vdos} show the VDOS of liquid sulfuryl chloride (SO$_2$Cl$_2$) and liquid Ga using the same color convention used in the main. Similarly to liquid sulfur in \cref{fig:s_si_vdos}, sulfuryl chloride has a very complex VDOS spectrum; additionally, the high-frequency peaks of the VDOS are aliased between 8 fs and 16 fs sampling times, and fold back on top of the VDOS spectrum at lower frequency. \Cref{fig:so2cl2_vdos} shows a similar phenomenology to the one of liquid sulfur: FlashMD NVE simulations overall violate equipartition, without a clear trend as a function of timestep length. The GLE thermostat recovers most of equipartition and ISRA purification recovers the correct peak features.

Liquid Ga, in analogy with liquid Si in \cref{fig:s_si_vdos}, is instead characterized by a very smooth VDOS, that lacks the typical sharp, isolated peaks of molecular liquids. As shown in \cref{fig:ga_vdos}, all FlashMD simulations satisfy equipartition with good accuracy. This suggests that, intuitively, FlashMD might struggle more in reproducing equipartition in systems with a ``complex'' VDOS spectrum.

\begin{figure*}[htbp]
    \centering
    \includegraphics[width=0.95\linewidth]{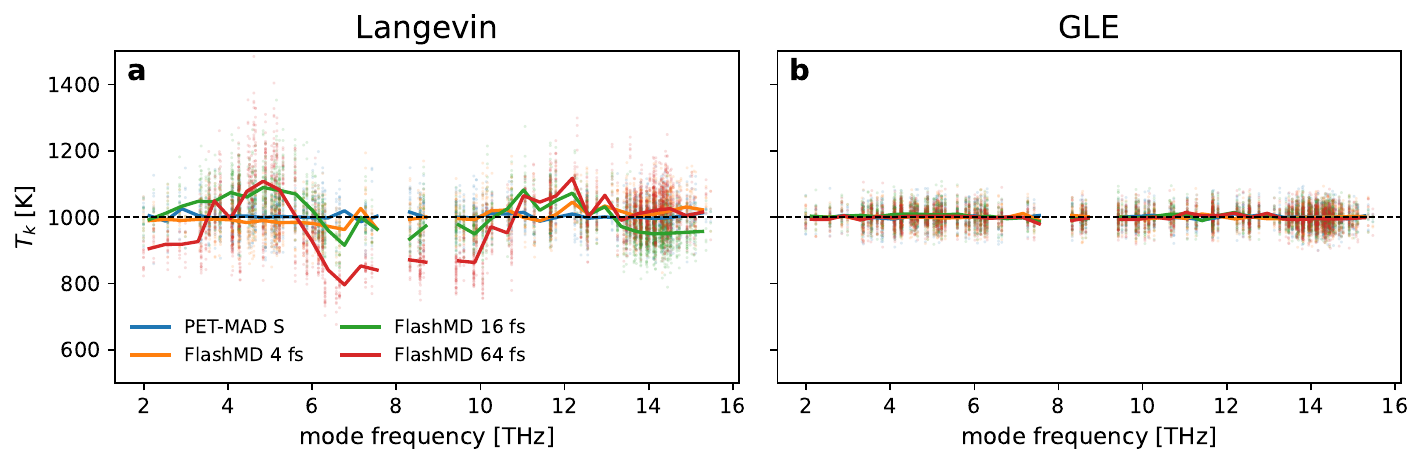}
    \caption{\textbf{a} Colored dots show the average kinetic temperature of each phonon mode of crystalline Si in an NVT simulation with the Langevin thermostat as a function of harmonic phonon frequency. Colored lines show a block average of the kinetic temperature over frequency windows. \textbf{b} same for an NVT simulation with the GLE thermostat.}
    \label{fig:silicon_phonons}
\end{figure*}

A more detailed analysis of equipartition can be performed for crystalline systems. \Cref{fig:silicon_phonons} analyses equipartition for crystalline silicon. In this case, we run MD simulations of a 1000-atom cell, project the mass-weighted velocities on the orthonormal basis formed by the harmonic phonon eigenvectors of crystalline Si and compute their average kinetic energy. We run simulations using PET-MAD-S and FlashMD models for 4, 16, and 64 fs in the NVE ensemble, and in the NVT ensemble using a white-noise Langevin and a GLE thermostat with a target temperature of 1000 K. \Cref{fig:silicon_phonons}~\textbf{a} shows the result of the simulations with the Langevin thermostat, plotting the kinetic temperature of all phonon modes as a function of their harmonic phonon frequency. The horizontal dashed line shows the thermostat target temperature; each dot in the figure shows the average kinetic temperature of one phonon mode; the total number of phonon modes is $3\times N = 3000$; the colored lines show the block-averaged temperature as a function of frequency: each block averages on a different number of points, as harmonic phonon frequencies are distributed unevenly along the frequency axis. However, the block-averaged temperature is a good qualitative indicator of how much equipartition is respected. The PET-MAD-S line almost perfectly overlaps with the target thermostat temperature, suggesting that equipartition is accurately respected in the reference simulation; FlashMD results instead show a deviation from equipartition that increases as model stride increases. \Cref{fig:silicon_phonons} \textbf{b} shows the same result for the GLE thermostat. The GLE thermostat enforces equipartition more effectively in all simulations, because its frequency-dependent friction is tuned to thermalize every vibrational mode efficiently. This highlights that employing a carefully chosen high-quality thermostat is even more important in FlashMD simulations. Corresponding data for the NVE simulation are not reported, as violations of equipartition are much worse than in the Langevin case.

\end{document}